\documentclass[aps,prd,twocolumn,superscriptaddress,nofootinbib]{revtex4-2}
\usepackage[dvipsnames]{xcolor}
\usepackage[normalem]{ulem}
\usepackage{orcidlink}
\usepackage{graphicx}
\usepackage[utf8]{inputenc}
\usepackage{amsmath}
\usepackage{amsfonts}
\usepackage{amssymb}
\usepackage{slashed}
\usepackage{booktabs}
\usepackage{multirow}
\usepackage{txfonts}
\usepackage{hyperref}
\hypersetup{hidelinks}
\allowdisplaybreaks

\begin{document}
\title{Near-threshold charm-strange and bottom-strange states in a quark-model coupled-channel framework}

\author{Gustavo H. Guerrero-Navarro\orcidlink{0000-0002-6277-4787}}
\author{Wen-Tong Ao}
\author{Zhi Yang\orcidlink{0000-0003-4371-1032}}
\email{zhiyang@uestc.edu.cn}
\affiliation{School of Physics, University of Electronic Science and Technology of China, Chengdu 610054, China}
\author{Guang-Juan Wang}
\affiliation{Advanced Science Research Center, Japan Atomic Energy Agency, Tokai, Ibaraki, 319-1195, Japan}
\author{Jia-Jun Wu}
\affiliation{School of Physical Sciences, University of Chinese Academy of Sciences (UCAS), Beijing 100049, China}
\affiliation{Southern Center for Nuclear-Science Theory (SCNT), Institute of Modern Physics, Chinese Academy of Sciences, Huizhou 516000, China}

\begin{abstract}
The four positive-parity $D_{sJ}$ states, $D_{s0}^*(2317)$, $D_{s1}(2460)$, $D_{s1}(2536)$ and $D_{s2}^*(2573)$, together with their bottom-strange analogues, provide a particularly instructive setting for studying the interplay between quark-model cores and nearby two-meson thresholds. We study these states and their $B_s$ analogues in a coupled-channel framework combining quark-model bare cores with molecular components. The parameters are fitted to finite-volume lattice QCD levels in the charm sector. 
By extending the earlier minimal-channel analysis to include the $D_s\eta$ channel, isospin-resolved $DK$ channels, bottom-strange partners and above-threshold poles, the present analysis provides a more complete investigation of the coupled-channel effects. 
The $D_{s0}^*(2317)$ and $B_{s0}^*$ poles lie at $2331.6$ and $5721.2$~MeV, respectively, $13.8$ and $22.3$~MeV above the measured ones. These discrepancies may be related to the tendency of some lattice calculations to underbind the $0^+$ state. However, the heavier $1^+$ and $2^+$ states agree with the measured masses within a few MeV, whereas the lighter of the two $B_{s1}$ states, predicted at $5772.8$~MeV, remains unobserved. Moreover, we predict a second, broad pole in each of the four sectors: at $2493-61i$~MeV ($0^+$) and $2632-64i$~MeV ($1^+$) for $c\bar s$, and at $5888-54i$~MeV ($0^+$) and $5944-56i$~MeV ($1^+$) for $b\bar s$.
These poles appear as a broad rise of the isoscalar $S$-wave phase shift, which falls from $180^\circ$ at threshold fixed by the bound state to about $125^\circ$--$133^\circ$ and then rises back through $180^\circ$. Because this is not the full $0^\circ\to180^\circ$ rise of an isolated narrow resonance, establishing these poles requires measuring the $D^{(*)}K$ ($\bar B^{(*)}K$) scattering phase-shift line shape rather than a peak in the invariant-mass spectrum. We also give the scattering lengths and effective ranges for $D^{(*)}K$ and $\bar B^{(*)}K$.
Further lattice calculations and experimental measurements are needed to fully understand these near-threshold states.
\end{abstract}
\maketitle

\flushbottom

\section{Introduction}


The charmed-strange mesons $D_{s0}^*(2317)$ and $D_{s1}(2460)$, discovered by BaBar~\cite{BaBar:2003oey} and CLEO~\cite{CLEO:2003ggt}, respectively, and later confirmed by Belle~\cite{Belle:2003guh} more than two decades ago, remain among the most debated hadrons.
They lie about $41$--$50$~MeV below the $D^{(*)}K$ thresholds, and their masses do not agree with the expectations of the quark model, which places the $0^+$ state near $2480$~MeV~\cite{Godfrey:1985xj,Capstick:1986ter,Isgur:1989vq}.
Their nature has been discussed as conventional $c\bar s$ mesons with unquenching effects~\cite{Hwang:2004cd,Simonov:2004ar,Zhou:2011sp}, as $DK$ and $D^*K$ molecules~\cite{Barnes:2003dj,Nowak:2003ra,Kolomeitsev:2003ac,Guo:2006fu,Gamermann:2006nm,Faessler:2007gv}, as tetraquarks~\cite{Cheng:2003kg,Browder:2003fk,Maiani:2004vq}, and as mixtures of these (see the reviews~\cite{Chen:2016spr,Dong:2017gaw,Guo:2017jvc,Yao:2020bxx}).
The interest is not only spectroscopic: near-threshold states are the place where the quark-model spectrum is distorted by hadronic thresholds, a problem shared with the $XYZ$ states in the hidden-charm sector and with the bottom-strange partners, for which a candidate has
recently been reported by LHCb~\cite{LHCb:2026knl}.
Experimental activity continues, with measurements of the isospin-violating decay $D_{s0}^*(2317)\to D_s\pi^0$~\cite{BESIII:2017vdm} and, recently, the observation of $D_{s0}^*(2317)\to D_s^*\gamma$~\cite{Belle:2025dtr}, which probe the internal structure of the state~\cite{Fu:2021wde,Zhang:2024usz}.

The four positive-parity $D_{sJ}$ states lie near the $D^{(*)}K$ thresholds and exhibit a selective pattern.
The two lowest, $D_{s0}^*(2317)$ and $D_{s1}(2460)$, are far below the quark-model values (by more than $100$~MeV for the $0^+$ state of the original model, and by $60$--$80$~MeV with respect to the refitted bare cores used here), while $D_{s1}(2536)$ and $D_{s2}^*(2573)$ agree with them to a few MeV.
Direct experimental information on $D^{(*)}K$ scattering is absent, which has hindered a quantitative interpretation, but lattice QCD now provides finite-volume energy levels at near-physical pion masses~\cite{Liu:2012zya,Mohler:2013rwa,Lang:2014yfa,Bali:2017pdv,Alexandrou:2019tmk} and $DK$ scattering amplitudes with a $D_{s0}^*(2317)$ pole~\cite{Cheung:2020mql}.
These data allow the quark-model picture and the hadronic picture to be connected through coupled-channel analyses~\cite{MartinezTorres:2014kpc}.

The extended nonperturbative Hamiltonian framework (NPHF)~\cite{Hall:2013qba,Wu:2014vma,Hall:2014uca,Liu:2015ktc,Yu:2025gzg} (previously called Hamiltonian effective field theory) provides a quantitative description of energy levels and scattering amplitudes within a hadronic-degree-of-freedom framework, naturally incorporating coupled-channel effects between bare quark-model states and the relevant hadronic channels. In Ref.~\cite{Yang:2021tvc}, this approach was applied to the four \(D_{sJ}\) states with the \(D^{(*)}K\) coupled channels, with each physical state described as a superposition of a bare quark-model core and hadronic continuum components. The bare mass is taken from the quark model, and the core--continuum coupling is given by the \({}^3P_0\) quark-pair-creation (QPC) mechanism~\cite{Micu:1968mk,LeYaouanc:1977fsz}. The direct channel--channel interaction is generated by vector-meson exchange~\cite{Lin:1999ad,Oset:2010tof,Zhao:2014gqa}. The few free parameters are fixed by the lattice QCD levels, and the same Hamiltonian yields finite-volume levels, infinite-volume \(T\)-matrix elements, pole positions, and the bare-core and molecular probabilities. The resulting description shows that \(S\)-wave \(D^{(*)}K\) coupling dominates for \(D_{s0}^*(2317)\) and \(D_{s1}(2460)\), whereas \(D\)-wave \(D^{(*)}K\) coupling dominates for \(D_{s1}(2536)\) and \(D_{s2}^*(2573)\). In terms of composition, \(D_{s0}^*(2317)\) and \(D_{s1}(2460)\) are mixtures of a bare \(c\bar s\) core with \(DK\) and \(D^*K\) components, respectively, while \(D_{s1}(2536)\) and \(D_{s2}^*(2573)\) are almost pure \(c\bar s\) states.

This picture can be tested in the bottom-strange sector, where heavy-quark flavor symmetry relates the bottom partners to their charmed counterparts. Using this symmetry, the same NPHF Hamiltonian predicts the bottom-strange partners without new parameters~\cite{Yang:2022vdb}: \(M_{B_{s0}^*}=5730.2^{+2.4}_{-1.5}\)~MeV and \(M_{B_{s1}}=5769.6^{+2.4}_{-1.6}\)~MeV. These masses agree with lattice QCD within uncertainties~\cite{Lang:2015hza}: \(m_{B_{s0}}=5711(13)(19)\)~MeV and \(m_{B_{s1}}=5750(17)(19)\)~MeV. Recently, LHCb reported a narrow candidate in the \(B_s^0\pi^0\) spectrum at \(5698.9\)~MeV~\cite{LHCb:2026knl}. The candidate lies about \(74\)~MeV below the \(B^-K^+\) threshold, analogous to \(D_{s0}^*(2317)\) in the charm sector, although its spin and parity remain undetermined. The NPHF value for the scalar partner of Ref.~\cite{Yang:2022vdb} lies about \(30\)~MeV above the LHCb candidate, and a similar overshoot persists in quark-model calculations even after coupled-channel dressing is included, indicating that the quantitative description of this near-threshold state remains an open challenge.

These developments belong to a broader literature on open-charm
states. In unitarized chiral approaches the scalar
$D_0^*(2300)$ is understood as two dynamically generated poles with
different SU(3) flavor content~\cite{Albaladejo:2016lbb}, and imposing
SU(3) constraints allows the second pole to be extracted from recent
lattice $D\pi$ data with minimal bias~\cite{Asokan:2022usm}. In the $1^+$ sector, a relativistic chiral
effective field theory study confirms $D_{s1}(2460)$ as a bound-state
pole and identifies $D_1(2430)$ with a two-pole structure, with all
these states of non-$q\bar q$ nature in the large-$N_c$
limit~\cite{Liang:2026hnt}. Two-pole
structures of this kind are now regarded as a generic feature of
coupled-channel chiral dynamics~\cite{Meissner:2020khl,Xie:2023cej,
Xie:2023jve}. A different, yet related, mechanism was found in the
relativistic Friedrichs--Lee--QPC scheme, where a single bare $q\bar q$
core coupled to the continuum produces a lower state together with a
higher companion pole; this includes the $D_{s0}^*(2317)$, for which a
companion state was predicted~\cite{Zhou:2020moj}. Very recently, a
closely analogous analysis combined the chiral unitary approach with
constituent-quark-model $c\bar s$ exchange to map out the $D_{sJ}$
spectrum in the $0^+,1^+,1^-$ and $2^-$ sectors, reproducing
$D_{s0}^*(2317)$ and $D_{s1}(2460)$ and predicting new
states~\cite{Wang:2025jcq}. For the bottom-strange partners, a
coupled-channel calculation with explicit bare-state mixing recently
showed how nearby quark-model configurations reshape the pole spectrum~\cite{He:2026zwx}. 

The minimal channel space of Refs.~\cite{Yang:2021tvc,Yang:2022vdb} captures the main features of these states. However, four aspects of the near-threshold physics motivate extending it.
(i) In the $0^+$ sector the $D_s\eta$ channel, whose threshold lies about $200$~MeV above the measured $D_{s0}^*(2317)$ mass, adds a further dynamical ingredient.
Unitarized chiral approaches include it~\cite{Kolomeitsev:2003ac,Guo:2006fu,Gamermann:2006nm,MartinezTorres:2011pr}, whereas in the $^3P_0$ picture the coupling proceeds through $s\bar s$ pair creation and is suppressed relative to $u\bar u$, $d\bar d$. The size of the resulting self-energy and of the $D_s\eta$ probability depends on the quark-model wave functions and on the $DK\to D_s\eta$ transition potential.
(ii) The $D^0K^+$ and $D^+K^0$ thresholds are $6$--$9$~MeV apart, not small compared with the $40$--$50$~MeV binding, so the isospin-resolved charge basis provides a more faithful description.
(iii) The region above the lowest thresholds can host a resonant second pole of each state.
(iv) The couplings of the states to their channels control their decays and production and are the natural link to other approaches~\cite{Cleven:2014oka,Faessler:2007gv,Guo:2006fu}. They are encoded in the residues of the $T$ matrix.

In this work we address these points within the NPHF framework of Ref.~\cite{Yang:2021tvc}. After updating the Godfrey--Isgur parameters, we include the isospin-resolved $D^{(*)}K$ and $D_s\eta$ channels and their bottom-strange partners, and locate the poles, including those above the lowest thresholds, with the complex-scaling method~\cite{Aguilar:1971ve,Balslev:1971vb,Moiseyev:1998gjp,Aoyama:2006hrz}. The effective couplings follow from the residues of the $T$ matrix, and the on-shell $T$ matrix gives the phase shifts, inelasticities and low-energy parameters of $D^{(*)}K$ and $\bar B^{(*)}K$ scattering. The paper is organized as follows: Section~\ref{sec:framework} describes the framework; Sec.~\ref{sec:fit} describes the fit to the lattice data and the numerical procedure; Sec.~\ref{sec:results} presents the finite-volume spectra, the pole positions and the couplings; and Sec.~\ref{sec:summary} summarizes the conclusions.


\section{Theoretical framework}
\label{sec:framework}

We follow the NPHF framework combined with the quark model and the $^3P_0$ mechanism developed in Refs.~\cite{Yang:2021tvc,Yang:2022vdb}, to which we refer for details that are unchanged. This section describes the ingredients of that framework.

\subsection{Nonperturbative Hamiltonian framework (NPHF)}
\label{sec:HEFT}

In the rest frame of the physical state the Hamiltonian is
\begin{equation}
\begin{split}
    H &= H_0 + H_I ,\\
    H_0 &= \sum_{\mathcal B}|\mathcal B \rangle \, m_{\mathcal B} \,\langle\mathcal B|
        + \sum_\alpha \int d^3{\bf k}\,
          |\alpha({\bf k})\rangle\, E_\alpha({\bf k})\,
          \langle \alpha({\bf k})| ,
\end{split}
    \label{eq:H}
\end{equation}
%
where $\mathcal B$ is a bare $Q\bar{s}$ core ($Q=c,b$) with mass $m_{\mathcal B}$ from the updated Godfrey--Isgur (GI) quark model (Sec.~\ref{sec:bare}), and $\alpha$ labels the two-body channels. A channel with mesons of masses $m_{\alpha1},m_{\alpha2}$ has single-meson energies $\omega_{\alpha i}(k)$ ($i=1,2$) and channel energy $E_\alpha(k)$:
\begin{align*}
\omega_{\alpha i}(k)&=\sqrt{m_{\alpha i}^2+k^2},\quad
E_\alpha(k)=\omega_{\alpha1}(k)+\omega_{\alpha2}(k).
\end{align*}
For $J^P=0^+$ we include $\{\,D^0 K^+,\; D^+ K^0,\; D_s^+\eta\,\}$ channels and the analogous $\{B^-K^+,\bar B^0K^0,B_s^0\eta\}$ in the bottom sector. The $1^+$ and $2^+$ sectors contain the $D^{*0}K^+$, $D^{*+}K^0$ ($B^{*-}K^+$, $\bar B^{*0}K^0$) channels in $S$ and $D$ waves, and for $2^+$ also the $D$-wave $DK$ ($\bar BK$) channels (see Table~\ref{tab:Bare_masses}). For the fit to the isospin-symmetric lattice data the $1^+$ charge channels are replaced by their isoscalar combination (Sec.~\ref{sec:fit-channels}).
The isospin-zero combination of the two $DK$ channels couples to the $I=0$ core, while the $I=1$ combination decouples up to isospin breaking. We keep the charge basis because the thresholds differ by $6.1$~MeV in the model ($8.8$~MeV for the physical masses).
Channels with $D_s^{(*)}\pi$ or $D_s\gamma$ arise only from isospin-breaking or electromagnetic couplings and are neglected.
The interaction Hamiltonian $H_I=\hat{g}+\hat{v}$ contains the core--continuum coupling and the direct channel--channel interaction, where $L_{\alpha/\beta}$ is the orbital angular momentum of channel $\alpha/\beta$,
\begin{align}
    \hat{g} &= \sum_{\alpha, \mathcal B}\int d^3{\bf k}\,
        \Bigl\{ |\alpha({\bf k})\rangle\, g^{L_\alpha}_{\alpha\mathcal B}(|{\bf k}|)\,
        \langle \mathcal B| + \mathrm{h.c.} \Bigr\} ,
    \label{eq:g}\\
    \hat{v} &= \sum_{\alpha,\beta}\int d^3{\bf k}\,d^3{\bf k}'\,
        |\alpha({\bf k})\rangle\,
        V^{L_\alpha L_\beta}_{\alpha\beta}(|{\bf k}|,|{\bf k}'|)\,
        \langle \beta({\bf k}')| .
    \label{eq:v}
\end{align}
%
An eigenstate $|\Psi\rangle$ of $H$ is a superposition of the bare core and the continuum,
\begin{align}
    |\Psi\rangle
      &= \sum_{\mathcal B} a_{\mathcal B}\,|\mathcal B\rangle
      + \sum_\alpha \int d^3{\bf q}\, b_\alpha({\bf q})\,
        |\alpha,{\bf q}\rangle ,\nonumber\\
    Z &= \sum_{\mathcal B}|a_{\mathcal B}|^2 ,\\
    X &= \sum_\alpha X_\alpha =\sum_\alpha\int d^3{\bf q}\,|b_\alpha({\bf q})|^2 ,
    \label{eq:physical}
\end{align}
with $Z$ the bare-core probability and $X_\alpha$ the probability of channel $\alpha$. They follow $Z + X = 1 $.
These quantities are given by the squared components of the eigenvectors (Sec.~\ref{sec:FV}) or the residues (Sec.~\ref{sec:Tmatrix}).

\subsection{Bare quark-model input and $^3P_0$ coupling}
\label{sec:bare}

The bare masses and wave functions come from the relativized GI model~\cite{Godfrey:1985xj} with the potential parameters refitted, as in Refs.~\cite{Yang:2021tvc,Yang:2022vdb}, to well-established mesons far from open thresholds~\cite{ParticleDataGroup:2026mpi}.
Here the fit is repeated with updated meson masses and includes the isospin-breaking parameter $\delta m=m_d-m_u=5.77 \pm 0.03$~MeV, needed to describe $\{\pi^0,\eta,\eta'\}$ as mixtures of $\{u\bar u,d\bar d,s\bar s\}$~\cite{Godfrey:1985sp}.
The parameter set therefore differs from that of Refs.~\cite{Yang:2021tvc,Yang:2022vdb} and is listed in Appendix~\ref{app:GI}. The resulting $Q\bar s$ cores, which are not used in the fit, are given in Table~\ref{tab:Bare_masses}.

The coupling $g^{L_\alpha}_{\alpha \mathcal B}$ is obtained from the $^3P_0$ quark-pair-creation model~\cite{Micu:1968mk,LeYaouanc:1977fsz,Kokoski:1985is,Page:1995rh,Ackleh:1996yt,Morel:2002vk,Ortega:2016mms}, in which the core couples to a meson pair through the creation of a $q\bar q$ pair with $J^{PC}=0^{++}$,
\begin{equation}
    g^{L_\alpha}_{\alpha \mathcal B}(|{\bf k}|)
      = \gamma_{\rm eff} \, I^{L_\alpha}_{\alpha \mathcal B}(|{\bf k}|)\,
        e^{-{\bf k}^2/(2\Lambda'^2)} ,
    \label{eq:g3P0}
\end{equation}
with $\Lambda'$ a cutoff that truncates the hard vertices of the naive model~\cite{Morel:2002vk,Ortega:2016mms}, and $I^{L_\alpha}_{\alpha B}$ the spatial overlap of the harmonic-oscillator wave functions of the core and of the two mesons, evaluated with the momentum fractions $m_3/(m_2+m_3)$ and $m_3/(m_1+m_3)$ of the created-pair mass $m_3$ and of the core-quark masses $m_{1,2}$.
Its angular-momentum recoupling is standard and given in Refs.~\cite{Roberts:1992esl,Yang:2022vdb}.

For $D_s^+\eta$ ($\bar{B}_s^0\eta$) the $\eta$ is taken in the quark-flavour basis with the lowest $1^1S_0$ states,
\begin{equation}
    |\eta\rangle
      = 0.497\,|u\bar u\rangle
      + 0.497\,|d\bar d\rangle
      - 0.711\,|s\bar s\rangle .
    \label{eq:eta-mixing}
\end{equation}
The overlap $c\bar s\to D_s\eta$ ($b\bar s\to \bar{B}_s\eta$) proceeds through the creation of an $s\bar s$ pair, picking the $s\bar s$ component of the $\eta$. The $u\bar u$ and $d\bar d$ components can be reached only through quark-line annihilation and are OZI suppressed~\cite{LeYaouanc:1988fx,LeYaouanc:1972vsx}.
Since the standard $^3P_0$ model is not meant for the creation of heavier pairs, we use the modified strength of Refs.~\cite{Kalashnikova:2005ui,Ferretti:2012zz},
\begin{equation}
    \gamma_{\rm eff} = \gamma\,\frac{m_n}{m_i} ,
    \label{eq:gammaeff}
\end{equation}
with $m_n=m_u,m_d$ and $m_i=m_u,m_d,m_s$ the mass of the pair created in channel $\alpha$: $m_u$ for $D^{(*)0}K^+$ ($B^{(*)-} K^+$), $m_d$ for $D^{(*)+}K^0$ ($\bar{B}^{(*)0} K^0$), $m_s$ for $D_s^{(*)+}\eta$ ($\bar{B}_s^{0(*)} \eta$).

\subsection{Vector-meson exchange potentials}
\label{sec:vexchange}
 
The direct interaction is generated by light-vector-meson exchange from the SU(4) Lagrangians~\cite{Lin:1999ad,Oset:2010tof,Zhao:2014gqa}
\begin{align}
    \mathcal{L}_{VPP}
      &= i g_{V}\,\mathrm{Tr}\!\left(\bigl[\partial_\mu P,\,P\bigr]\,V^\mu\right) , \nonumber\\
    \mathcal{L}_{VVV}
      &= i g_{V}\,\mathrm{Tr}\!\left(\bigl(V^\nu\,\partial_\mu V_\nu-\partial_\mu V_\nu\,V^\nu\bigr)\,V^\mu\right) ,
    \label{eq:LVPP}
\end{align}
with the $4\times4$ pseudoscalar and vector matrices
\begin{align}
    P &=
\begin{pmatrix}
\frac{\pi^0}{\sqrt{2}} + \frac{\eta}{\sqrt{3}} + \frac{\eta'}{\sqrt{6}} & \pi^+ & K^+ & \bar{D}^0 \\[6pt]
\pi^- & -\frac{\pi^0}{\sqrt{2}} + \frac{\eta}{\sqrt{3}} + \frac{\eta'}{\sqrt{6}} & K^0 & D^- \\[6pt]
K^- & \bar{K}^0 & -\frac{1}{\sqrt{3}}\eta + \sqrt{\frac{2}{3}} \eta' & D_s^- \\[6pt]
D^0 & D^+ & D_s^+ & \eta_c
\end{pmatrix},
\label{eq:phi}\\
    V &=
\begin{pmatrix}
\frac{\rho^0}{\sqrt{2}} + \frac{\omega}{\sqrt{2}} & \rho^+ & K^{*+} & \bar{D}^{*0} \\[6pt]
\rho^- & -\frac{\rho^0}{\sqrt{2}} + \frac{\omega}{\sqrt{2}}  & K^{*0} & D^{*-} \\[6pt]
K^{*-} & \bar{K}^{*0} & \phi & D_s^{*-} \\[6pt]
D^{*0} & D^{*+} & D_s^{*+} & J/\psi
\end{pmatrix}.
\label{eq:V}
\end{align}
The $\mathcal L_{VPP}$ term provides the $DDV$, $D_sD_s V$, $KKV$ and $K\eta V$ vertices of the pseudoscalar--pseudoscalar channels, while $\mathcal L_{VVV}$ provides the $D^*D^*V$ vertex needed for the vector--pseudoscalar $D^*K$ channels of the $1^+$ and $2^+$ sectors, where the kaon couples through $\mathcal L_{VPP}$.
Because of the sizable SU(4) breaking we do not use the same coupling for the $D^{(*)}D^{(*)}V$ and $KKV$ vertices. They are combined in one constant $g_c\propto g_{D^{(*)}D^{(*)}V}\,g_{KKV}$ fitted to lattice data~\cite{Yang:2021tvc}.
Heavy-quark spin symmetry implies $g_{D^*D^*V}=g_{DDV}$ (and likewise for $\bar B^{(*)}$ in Sec.~\ref{sec:HQSS}), so that the same $g_c$ enters the $DK$ and $D^*K$ potentials. Therefore in the $S$ wave and the heavy-quark limit the $D^*K$ potential reduces to the $DK$ one times the overlap $\boldsymbol\epsilon\cdot\boldsymbol\epsilon'^{*}$ of the $D^*$ polarizations.
For two-body transition with 4-momenta $(p_1,p_2)\to(p_3,p_4)$ we obtain the potential matrix elements for each channel  $D^0K^+$, $D^+K^0$, $D_s^+\eta$ 
\begin{widetext}
\begin{align}
   \mathcal V_{D^0K^+\to D^0K^+} &= \frac{g_c}{2}
      \left(\frac{s-u}{t-m_{\rho^0}^2} + \frac{s-u}{t-m_\omega^2} \right)
      \Bigg|^{p_1=p_{D^0},\,p_3=p_{D^0}}_{p_2=p_{K^+},\,p_4=p_{K^+}} ,\\
   \mathcal V_{D^+K^0 \to D^+K^0} &= \frac{g_c}{2}
      \left(\frac{s-u}{t-m_{\rho^0}^2} + \frac{s-u}{t-m_\omega^2} \right)
      \Bigg|^{p_1=p_{D^+},\,p_3=p_{D^+}}_{p_2=p_{K^0},\,p_4=p_{K^0}} ,\\
   \mathcal V_{D_s^+\eta \to D_s^+\eta} &= 0 ,\\
   \mathcal V_{D^0K^+\to D^+K^0} &= \mathcal V_{D^+K^0 \to D^0K^+}
      = g_c \frac{s-u}{t-m_{\rho^\pm}^2}
      \Bigg|^{p_1=p_{D^0},\,p_3=p_{D^+}}_{p_2=p_{K^+},\,p_4=p_{K^0}} ,\\
   \mathcal V_{D^0K^+\to D_s^+\eta} &= \mathcal V_{D_s^+\eta \to D^0K^+}
      = - \frac{g_c}{\sqrt{3}}
        \left( 2\frac{s-u}{t-m_{K^{*+}}^2}
        + \frac{s-t}{u-m_{D^{*0}}^2} \right)
      \Bigg|^{p_1=p_{D^0},\,p_3=p_{D_s^{+}}}_{p_2=p_{K^+},\,p_4=p_{\eta}} ,\\
   \mathcal V_{D^+K^0 \to D_s^+\eta} &= \mathcal V_{D_s^+\eta \to D^+K^0}
      = - \frac{g_c}{\sqrt{3}}
        \left( 2\frac{s-u}{t-m_{K^{*0}}^2}
        + \frac{s-t}{u-m_{D^{*+}}^2} \right)
      \Bigg|^{p_1=p_{D^+},\,p_3=p_{D_s^{+}}}_{p_2=p_{K^0},\,p_4=p_{\eta}} ,
    \label{eq:potentials}
\end{align}
\end{widetext}
where the Mandelstam variables are
\begin{align*}
    s &= (p_1+p_2)^2 = (p_3+p_4)^2 ,\\
    u &= (p_1-p_4)^2 = (p_2-p_3)^2 ,\qquad
    t = (p_1-p_3)^2 = (p_2-p_4)^2 .
\end{align*}
and the 4-momenta of the external mesons are those of the channels indicated. The potential involves the exchange of $\rho$, $\omega$, $K^*$ in the $t$ channel and $D^{*}$ in the $u$ channel.
The $DK\to D_s\eta$ transition is thus driven by $K^*$ exchange in the $t$ channel and by $D^*$ exchange in the $u$ channel.

The $1^+$ and $2^+$ potentials, which follow from $\mathcal L_{VPP}$ and $\mathcal L_{VVV}$ with the flavor structure of Eq.~\eqref{eq:potentials} ($\rho^0$ and $\omega$ exchange in the diagonal and $\rho^\pm$ exchange in the off-diagonal charge-basis entries), and the bottom-sector ones are given in Ref.~\cite{Yang:2022vdb} and are used with $D^{(*)}\to \bar B^{(*)}$ (Sec.~\ref{sec:HQSS}).
Each vertex carries the form factor
\begin{equation}
    \mathcal{F}({\bf p}) = \frac{\Lambda^2}{\Lambda^2+{\bf p}^2}
    \label{eq:formfactor}
\end{equation}
with ${\bf p}$ the center of mass 3-momentum of the initial or final meson at the vertex.
The cutoff $\Lambda$ is a scheme parameter whose dependence is studied in Sec.~\ref{sec:results}.

\paragraph{Partial-wave projection.}
For the pseudoscalar--pseudoscalar $0^+$ sector the $S$-wave projection is
\begin{equation}
    v^{0}_{\alpha\beta}({\bf p}_i,{\bf p}_f)
      = \frac{1}{2}\int_{-1}^{1} d(\cos\vartheta)\,
        \mathcal V_{\alpha\beta}({\bf p}_i,{\bf p}_f,\cos\vartheta) ,
    \label{eq:Swave}
\end{equation}
with $\vartheta$ the angle between ${\bf p}_i$ and ${\bf p}_f$, and the NPHF potential is related to the relativistic amplitude by~\cite{Kalashnikova:2005ui}
\begin{equation}
\begin{split}
        V_{\alpha\beta}(k,k')
  = \frac{4\pi}{(2\pi)^3}\,
    \frac{v^{0}_{\alpha\beta}(k,k')}
    {\sqrt{2\omega_{\alpha1}(k)\,2\omega_{\alpha2}(k)}\,
     \sqrt{2\omega_{\beta1}(k')\,2\omega_{\beta2}(k')}} ,
\end{split}
    \label{eq:Vsch}
\end{equation}
where the $\omega$ are the energies of the two mesons of the initial ($\alpha$, momentum $k$) and final ($\beta$, momentum $k'$) pair.
For the vector--pseudoscalar channels $D^*K$ and $B^*K$, with $S$--$D$ mixing, the projection is performed in the $|J L S\rangle$ basis with the spin recoupling of the polarization vector; the resulting matrices $V^{J L_\alpha L_\beta}_{\alpha\beta}$ are given in Refs.~\cite{Yang:2022vdb,Li:2019qvh,Jing:2024mag}. Eq.~\eqref{eq:Swave} with a Legendre weight alone would not be sufficient there.

\subsection{Finite-volume Hamiltonian}
\label{sec:FV}

In a cubic box of side $L$ with periodic boundary conditions the momenta are $k_n=\frac{2\pi}{L}\sqrt n$, $n=n_x^2+n_y^2+n_z^2$.
The couplings and potentials are discretized as~\cite{Yang:2022vdb}
\begin{align}
    \tilde{g}^{L_\alpha}_{\alpha \mathcal B}(k_n)
      &= \sqrt{\frac{C_3(n)}{4\pi}}\left(\frac{2\pi}{L}\right)^{3/2}
         g^{L_\alpha}_{\alpha \mathcal B}(k_n) , \label{eq:discg}\\
    \tilde{V}^{L_\alpha L_\beta}_{\alpha\beta}(k_{n_1},k_{n_2})
      &= \frac{\sqrt{C_3(n_1)C_3(n_2)}}{4\pi}\left(\frac{2\pi}{L}\right)^{3}
         V^{L_\alpha L_\beta}_{\alpha\beta}(k_{n_1},k_{n_2}) ,
    \label{eq:discV}
\end{align}
with $C_3(n)$ the number of ways of writing $n=n_x^2+n_y^2+n_z^2$.
The Hamiltonian matrix is
\begin{equation}
    H =
    \begin{pmatrix}
        m_{\mathcal B} & \tilde g^T_{\alpha \mathcal B} \\[4pt]
        \tilde g_{\alpha \mathcal B} & H_0^{\rm disc} + \tilde V
    \end{pmatrix} ,
    \label{eq:HFV}
\end{equation}
where $H_0^{\rm disc}={\rm diag}\,E_\alpha(k_n)$.
Its dimension is $1+3N$ for $0^+$ (one core, three channels, $N$ momenta per channel). For $1^+$ it is $2+2N$ (two cores, the isoscalar $D^*K$ channel in $S$ and $D$ wave) in the form used in the fit and $2+4N$ in the charge basis, with the structure given in Ref.~\cite{Yang:2022vdb}. $N=600$ was shown to be sufficient in the $D_s$ analysis, and we verified that this holds with the $D_s\eta$ channel.
The eigenvalues are the finite-volume levels compared with the lattice data of Refs.~\cite{Bali:2017pdv,Lang:2014yfa}, and the squared eigenvector components give $Z=|a|^2$ and $X_\alpha=\sum_n C_3(n)\,|b_\alpha(k_n)|^2$.
The probabilities are defined at fixed $L$ and are not observables. The infinite-volume counterparts follow from the residues.

\subsection{Infinite-volume $T$-matrix, poles and residues}
\label{sec:Tmatrix}

The channel interaction $V$ of Eq.~\eqref{eq:Vsch} alone defines a background amplitude,
\begin{equation}
    t^{\rm bg}_{\alpha\beta}(k,k';E)
      = V_{\alpha\beta}(k,k')
      + \sum_{\nu}\int q^2 dq\,
        \frac{V_{\alpha\nu}(k,q)\,t^{\rm bg}_{\nu\beta}(q,k';E)}
             {E - E_{\nu}(q) + i\epsilon} ,
    \label{eq:LS}
\end{equation}
and the full amplitude is obtained from the same equation with $V$ replaced by the energy-dependent kernel
\begin{equation}
    K_{\alpha\beta}(k,k';E)=V_{\alpha\beta}(k,k')
      +\sum_{\mathcal B}\frac{g_{\alpha\mathcal B}(k)\,g_{\beta\mathcal B}(k')}{E-m_{\mathcal B}} ,
    \label{eq:kernel}
\end{equation}
that is, $T=K+K\,G_0\,T$ with $G_0=1/(E-E_\nu(q)+i\epsilon)$. The vertices are real for real momenta; no complex conjugate is taken in Eq.~\eqref{eq:kernel}, as required for the continuation to complex momenta (Sec.~\ref{sec:CSM}). The amplitude separates as~\cite{Kalashnikova:2005ui}
\begin{equation}
\begin{split}
    T_{\alpha\beta}(k,k';E) &= t^{\rm bg}_{\alpha\beta}(k,k';E)\\
      &\quad + \sum_{\mathcal B\mathcal B'}\Gamma_{\alpha\mathcal B}(E,k)\,
        \bigl[E-m-\Sigma(E)\bigr]^{-1}_{\mathcal B\mathcal B'}\,
        \Gamma_{\beta\mathcal B'}(E,k') ,
\end{split}
    \label{eq:tres}
\end{equation}
with $m={\rm diag}(m_{\mathcal B})$, the dressed vertex and the self-energy
\begin{widetext}
\begin{equation}
    \Gamma_{\alpha\mathcal B}(E,k)=g_{\alpha\mathcal B}(k)+\sum_\nu\int q^2dq\,
      \frac{t^{\rm bg}_{\alpha\nu}(k,q;E)\,g_{\nu\mathcal B}(q)}{E-E_\nu(q)+i\epsilon},
    \qquad
    \Sigma_{\mathcal B\mathcal B'}(E)=\sum_\alpha\int q^2dq\,
      \frac{g_{\alpha\mathcal B}(q)\,\Gamma_{\alpha\mathcal B'}(E,q)}{E-E_\alpha(q)+i\epsilon} .
    \label{eq:selfenergy}
\end{equation}
\end{widetext}
For a single core ($0^+$) the matrices reduce to numbers. The poles of $T$ are the zeros of $\det[E-m-\Sigma(E)]$. The poles of $t^{\rm bg}$ are canceled by the resonant term, and only in the limit $\gamma\to0$ they become poles of $T$. They are sought on the sheet specified by the signs of ${\rm Im}\,p_\alpha$, where $p_\alpha(E)=\lambda^{1/2}(E^2,m_{\alpha1}^2,m_{\alpha2}^2)/2E$ is the on-shell momentum of channel $\alpha$ and the sheet is physical for channel $\alpha$ if ${\rm Im}\,p_\alpha>0$.
A pole at $E_0=M-i\Gamma/2$ between two thresholds is thus unphysical for the lower channel(s) and physical for the upper one, which we denote by the sign pattern of the channels.

Near a pole the $T$ matrix factorizes, $T_{\alpha\beta}(k,k';E)\simeq G_\alpha(k)\,G_\beta(k')/(E-E_0)$, with, for a single core,
\begin{equation}
    G_\alpha(k)=\sqrt{Z}\,\Gamma_\alpha(E_0,k) ,\qquad
    Z=\Bigl[1-\Sigma'(E_0)\Bigr]^{-1} .
    \label{eq:g-tbg}
\end{equation}
The residue $G_\alpha^2\equiv\lim_{E\to E_0}(E-E_0)\,T_{\alpha\alpha}(p_0,p_0;E)$, evaluated at the on-shell momentum $p_0=p_\alpha(E_0)$, is therefore the bare coupling dressed by the rescattering in the channels. It defines the coupling of the state to channel $\alpha$ and is the quantity that enters Eq.~\eqref{eq:gDK}.
To compare with the bare vertex at the same momentum we also give $G_\alpha(0)^2$, the residue of the off-shell amplitude $T_{\alpha\alpha}(0,0;E)$ at zero momentum.
Since $G_\alpha(k)$ inherits the Gaussian form factor of the $^3P_0$ vertex, which becomes $e^{+\kappa^2/2\Lambda'^2}$ at $k=i\kappa$, with $\kappa\equiv\sqrt{-p^2}>0$ the binding momentum, the two differ appreciably when $\kappa$ is not small compared with $\Lambda'$.
For a resonance $Z$ is complex and has no probabilistic meaning.
For a bound state, $E_0$ is real, $Z$ is the probability of the bare core, $G_\alpha(q)$ is real, and $\psi_\alpha(q)=G_\alpha(q)/[E_0-E_\alpha(q)]$ is the radial wave function of channel $\alpha$, whose norm
\begin{equation}
    X_\alpha=\int_0^\infty q^2dq\,\frac{G_\alpha(q)^2}{[E_0-E_\alpha(q)]^2}
    \label{eq:Xinf}
\end{equation}
is the probability of channel $\alpha$ in infinite volume. Since the potential does not depend on the energy, $Z+\sum_\alpha X_\alpha=1$.
Near the $D_{s0}^*$ pole the coupling to its components is parametrized by the effective Lagrangian~\cite{Cleven:2014oka}
\begin{equation}
    \mathcal{L}_{\rm Mol}
      = \mathbf{g}_{DK}\, D_{s0}^{*+}
        \bigl(D^{+\dagger} K^{0\dagger} + D^{0\dagger} K^{+\dagger}\bigr)
      + \mathbf{g}_{D_s\eta}\, D_{s0}^{*+} D_s^{+\dagger}\eta^\dagger
      + \mathrm{H.c.} ,
    \label{eq:mol_Lagrangian}
\end{equation}
where $\mathbf g_{DK}$ is the coupling to each charged $DK$ channel, and its relation to the residue is
\begin{equation}
    \mathbf{g}_\alpha^2
      = 16\pi^2\, M\, \omega_{\alpha1}(p_0)\,\omega_{\alpha2}(p_0)\,
        G_\alpha(p_0)^2 ,
    \label{eq:gDK}
\end{equation}
with $\omega_{\alpha i}(p_0)=\sqrt{m_{\alpha i}^2+p_0^2}$ the energies of the two mesons at $p_0$.
Eq.~\eqref{eq:gDK} follows from matching $T^{\rm NPHF}\simeq G^2/(E-M)$ to the relativistic $S$-wave amplitude $\mathcal M\simeq\mathbf g^2/(s-M^2)$, $s-M^2\simeq2M(E-M)$, through Eq.~\eqref{eq:Vsch}.
The same definitions apply to $B_{s0}^*$ with $DK \mapsto \bar{B}K$, $D_s\eta\mapsto \bar{B}_s\eta$.
We evaluate the couplings only for the bound states, for which $p_0=i\kappa_\alpha$ lies on the positive imaginary axis of each channel and $G_\alpha^2$ and $\mathbf g_\alpha$ are real.

\subsection{Complex scaling in momentum space}
\label{sec:CSM}

Poles on unphysical sheets are not eigenvalues of the Hermitian finite-volume Hamiltonian, whose levels are real.
In this work the lattice data are used only to fix the parameters, while the poles are then searched for in the infinite volume with the complex-scaling method~\cite{Aguilar:1971ve,Balslev:1971vb,Moiseyev:1998gjp,Aoyama:2006hrz}, in momentum space as in Ref.~\cite{Chen:2023eri}.
The formulation in a periodic box, $L\to e^{i\theta}L$~\cite{Yu:2023ucq}, is an alternative that we do not use.

\paragraph{Rotated Schr\"odinger equation.}
The eigenvalue problem $H|\Psi\rangle=E|\Psi\rangle$ in the basis $\{|\mathcal B\rangle,|\alpha,q\rangle\}$ reads
\begin{widetext}
\begin{align}
    m_{\mathcal B}\,a_{\mathcal B}+\sum_\alpha\int q^2dq\,g_{\alpha\mathcal B}(q)\,\psi_\alpha(q)&=E\,a_{\mathcal B} ,\\
    E_\alpha(q)\psi_\alpha(q)+\sum_{\mathcal B} a_{\mathcal B}\,g_{\alpha\mathcal B}(q)+\sum_\beta\int q'^2dq'\,V_{\alpha\beta}(q,q')\psi_\beta(q')&=E\,\psi_\alpha(q) ,
    \label{eq:Schr}
\end{align}
\end{widetext}
with $\psi_\alpha=b_\alpha$ of Eq.~\eqref{eq:physical}.
The complex scaling rotates all momenta, $q\to q\,e^{-i\theta}$, $\theta>0$ (the conjugate of $r\to r\,e^{i\theta}$), so that every integral runs over the ray ${\rm arg}\,q=-\theta$, $\int_0^\infty q^2dq\to e^{-3i\theta}\int_0^\infty q^2dq$, and the channel energies become $E_\alpha(q)=\omega_{\alpha1}(q)+\omega_{\alpha2}(q)$ with complex $q$.
All functions entering Eq.~\eqref{eq:Schr} must be the analytic continuations of the real-momentum ones: the vertices $g_{\alpha\mathcal B}(q)$ and the form factors, and the exchange potentials, whose Mandelstam variables, energies and, for $D^*K$, polarization-vector contractions are evaluated at complex $q$. In the latter the complex conjugation of the polarization vectors acts only on the explicit imaginary unit, and no real or imaginary part is taken of any continued function: the continued potentials are complex on the ray, and discarding their imaginary part destroys the $\theta$ independence of the resonance eigenvalue. The couplings enter without complex conjugation, so the rotated Hamiltonian is complex symmetric rather than Hermitian.
By the Aguilar--Balslev--Combes theorem~\cite{Aguilar:1971ve,Balslev:1971vb}: (i) bound-state energies do not depend on $\theta$; (ii) the continuum of each channel is rotated into a ray starting at its threshold $W_\alpha=m_{\alpha 1} + m_{\alpha 2}$ with $\arg(E-W_\alpha)\simeq-2\theta$ near threshold (bending towards $-\theta$ at large $q$ for relativistic kinematics~\cite{Chen:2023eri}); (iii) a resonance pole $E_0$ becomes a square-integrable eigenstate with $\theta$-independent energy once
\begin{equation}
    \theta > \tfrac12\left|\arg(E_0-W_\alpha)\right|
    \quad\text{for all channels $\alpha$ open at } {\rm Re}\,E_0 .
    \label{eq:thetamin}
\end{equation}
The bare states are discrete, localized states and are not rotated.
The upper limit of $\theta$ is set by the singularities of the continued potential and form factors: the poles of Eq.~\eqref{eq:formfactor} at $q=\pm i\Lambda$, the boundedness of $e^{-q^2/2\Lambda'^2}$ ($\theta<\pi/4$), and the exchange propagators, which can produce left-hand-cut singularities~\cite{Yu:2025gzg}.
In practice the second poles are identified as the eigenvalues that remain unchanged when $\theta$ and the momentum mesh are varied.

\subsection{On-shell scattering amplitudes}
\label{sec:scattering}

For real energies the amplitude is obtained from Eq.~\eqref{eq:LS} with the kernel $K$ of Eq.~\eqref{eq:kernel} in place of $V$, which is equivalent to Eq.~\eqref{eq:tres}. The momentum integrals are taken along the ray $q=x\,e^{-i\varphi}$, $x\in(0,\infty)$, which passes below the on-shell singularities, and the solution is continued to the on-shell momenta $p_\alpha(E)$ with the Nystr\"om formula. We use $\varphi=0.3$ and have checked that the results do not depend on it. The angle $\varphi$ is a contour angle for real $E$ and is independent of the complex-scaling angle $\theta$ of Sec.~\ref{sec:CSM}.
The $S$ matrix of the open channels is
\begin{equation}
\begin{split}
    S_{\alpha\beta}(E)&=\delta_{\alpha\beta}
      -2\pi i\sqrt{\varrho_\alpha\varrho_\beta}\;T_{\alpha\beta}(p_\alpha,p_\beta;E),\\
    \varrho_\alpha&=\frac{p_\alpha\,\omega_{\alpha1}(p_\alpha)\,\omega_{\alpha2}(p_\alpha)}{E},
\end{split}
    \label{eq:Smatrix}
\end{equation}
with $p_\alpha=p_\alpha(E)$. Above both $D^{(*)}K$ thresholds the isospin amplitudes are obtained by projecting the charge-basis matrix $X=S,T$,
\begin{equation}
    X_{I=0,1}=\tfrac12\left(X_{11}+X_{22}\pm X_{12}\pm X_{21}\right),
    \label{eq:isoproj}
\end{equation}
where $1$ and $2$ denote the $D^{(*)0}K^+$ and $D^{(*)+}K^0$ channels, and we write
\begin{equation}
    S_{I}(E)=\zeta_I(E)\,e^{2i\delta_I(E)} ,\qquad I=0,1,
    \label{eq:SI}
\end{equation}
with $\delta_I$ the phase shift and $\zeta_I=|S_I|\le1$ the inelasticity. Between the two thresholds only the channel $1$ is open and the phase, inelasticity and amplitude are those of $X_{11}$. The phase is normalized to $\delta_0=180^\circ$ at the lowest threshold, as required by Levinson's theorem for one bound state (the $D$-wave phase starts at zero). The same definitions apply to the bottom sector.

The scattering length $a_0$ and effective range $r_0$ are defined by
\begin{equation}
    p\cot\delta_0(p)=\frac{1}{a_0}+\frac12\,r_0\,p^2+\mathcal O(p^4),
    \label{eq:ERE}
\end{equation}
so that $a_0<0$ for a channel with a bound state. They are evaluated with isospin-averaged meson masses, where the isoscalar channel has a single threshold, from a fit in the range $p\simeq8$--$35$~MeV.

\subsection{Heavy-quark symmetry and the bottom-strange sector}
\label{sec:HQSS}

In the heavy-quark limit the light degrees of freedom decouple from the heavy-quark flavor and spin~\cite{Wise:1992hn,Manohar:2000dt,Yan:1992gz,Burdman:1992gh}.
Heavy-quark flavor symmetry relates the $c\bar s$ and $b\bar s$ sectors: the $^3P_0$ coupling, the $BBV$ and $DDV$ couplings and the light-meson dynamics are the same, so that the constants $\gamma$, $\Lambda'$, $g_c$ and $\Lambda$ determined from the $D_s$ lattice data can be used unchanged for the $B_s$ states.
Heavy-quark spin symmetry relates $D_{s0}^*(2317)$ to $D_{s1}(2460)$ (the $j_l=\tfrac12$ doublet) and $D_{s1}(2536)$ to $D_{s2}^*(2573)$ (the $j_l=\tfrac32$ doublet), which fixes the $S$/$D$-wave couplings of the $1^+$ cores.
Following Ref.~\cite{Yang:2022vdb} no parameter is refitted in the bottom sector, and the $B_s$ spectrum has no additional free parameters. The $b\bar s$ bare masses and wave functions and the relevant $B^{(*)}$ meson masses are obtained from the same GI parameters as in the $D_s$.
Corrections of order $1/m_Q$ are not included.
The $\bar{B}_s\eta$ threshold lies $190$~MeV above the $B_{s0}^*$ pole, comparable to the $187$~MeV gap in the charm case, so that this channel is expected to be as small as $D_s\eta$.

\section{Fit to lattice data and numerical procedure}
\label{sec:fit}

\subsection{Channel space and isospin normalization}
\label{sec:fit-channels}

The $0^+$ and $1^+$ sectors are treated in two different, but equivalent, channel bases.
In the $0^+$ sector the Hamiltonian is written in the charge basis $\{D^0K^+,D^+K^0,D_s^+\eta\}$ with the hadron masses of the refitted quark model, because the $D^0K^+$ and $D^+K^0$ thresholds of the model, $2359.9$ and $2365.9$~MeV, are split by $6.1$~MeV ($8.8$~MeV for the physical masses), a sizable fraction of the binding energy.
The core couples to the two $DK$ channels with the same strength: the bare vertices $g_{D^0K^+\mathcal B}$ and $g_{D^+K^0 \mathcal B}$ differ only through the $u$--$d$ mass difference in the wave functions, by $0.06\%$ (Table~\ref{tab:couplings}).
Only the isoscalar combination
\begin{equation}
    |DK,I=0\rangle=\tfrac{1}{\sqrt2}\bigl(|D^0K^+\rangle+|D^+K^0\rangle\bigr)
    \label{eq:DKI0}
\end{equation}
therefore couples to the core, with strength $\sqrt2\,g_{D^0K^+\mathcal B}$, while the isovector combination decouples up to isospin breaking.
In the isospin limit the potentials of Eq.~\eqref{eq:potentials} project onto
\begin{equation}
\begin{split}
    V^{I=0}_{DK\to DK}
      &=\tfrac12\bigl(V_{D^0K^+\to D^0K^+}+V_{D^+K^0\to D^+K^0}\bigr)\\
      &\quad +V_{D^0K^+\to D^+K^0}\\
      &=\frac{g_c}{2}\left(3\,\frac{s-u}{t-m_\rho^2}+\frac{s-u}{t-m_\omega^2}\right) ,
\end{split}
    \label{eq:VI0}
\end{equation}
and $V^{I=0}_{DK\to D_s\eta}=\sqrt2\,V_{D^0K^+\to D_s^+\eta}$, whereas the isovector projection $\propto(V_\omega-V_\rho)/2$ nearly vanishes.

The $1^+$ sector enters the fit only through isospin-symmetric lattice levels, and for the fit we describe it with a single isospin-averaged $D^*K$ channel in $S$ and $D$ wave, $m_{D^*}=(m_{D^{*0}}+m_{D^{*+}})/2$, $m_K=(m_{K^+}+m_{K^0})/2$, which represents the state $|D^*K,I=0\rangle$ defined as in Eq.~\eqref{eq:DKI0}.
For the two sectors to share the parameters $\gamma$, $\Lambda'$ and $g_c$, as required by heavy-quark spin symmetry for the $j_l=\tfrac12$ doublet, this channel has to be normalized as the isoscalar combination of the charge channels: its $^3P_0$ vertex is $\sqrt2$ times the $D^{*0}K^+$ vertex, and its potential is the $I=0$ projection, Eq.~\eqref{eq:VI0}, of the vector-exchange potential with $D\to D^*$.
This normalization cannot be traded for a redefinition of the parameters after the fit: a factor $\sqrt2$ in the vertex or $\tfrac12$ in the potential of one sector only cannot be absorbed in $\gamma$ or $g_c$, which are common to both sectors.
An overall convention common to both sectors can, on the other hand, be absorbed: with Eqs.~\eqref{eq:DKI0} and \eqref{eq:VI0} the Hamiltonians of both sectors reduce, in the isospin limit, to the single-channel ones of Ref.~\cite{Yang:2021tvc} with the replacements
\begin{equation}
    \gamma_{\rm ref}=\sqrt2\,\gamma ,\qquad
    g_{c,\rm ref}=g_c/2 ,
    \label{eq:convention}
\end{equation}
where the subscript ``ref'' denotes the normalization of Ref.~\cite{Yang:2021tvc}; we use this to compare the parameters (Sec.~\ref{sec:res-bare}).
In practice, the finite-volume Hamiltonian of the $1^+$ sector used in the fit is that of Ref.~\cite{Yang:2021tvc} evaluated at $\sqrt2\,\gamma$ and $g_c/2$, so that the parameters of Table~\ref{tab:fitpars} are those of the charge basis and are the same in both sectors.
The pole search and the finite-volume compositions of Sec.~\ref{sec:res-poles} use the $1^+$ Hamiltonian in the charge basis $\{D^{*0}K^+,D^{*+}K^0\}$, with the single-charge vertices and the charge-basis potentials, which is equivalent to the isospin-averaged channel up to isospin breaking.
The $2^+$ sector and the bottom sector are treated in the same way, with $D^{(*)}\to\bar B^{(*)}$ for the latter.

\subsection{Lattice input and $\chi^2$}
\label{sec:fit-chi2}

The free parameters of the Hamiltonian are the vector-exchange coupling $g_c$, the cutoff $\Lambda'$ and the strength $\gamma$ of the $^3P_0$ vertex.
The cutoff $\Lambda$ of the form factor~\eqref{eq:formfactor} is a scheme parameter and is kept fixed at $0.8$, $1.0$ and $1.2$~GeV, with an independent fit for each value.
Everything else is an input: the bare masses, the harmonic-oscillator wave functions and the hadron masses from the refitted quark model, the $\eta$ mixing of Eq.~\eqref{eq:eta-mixing}, and the physical masses of the exchanged vector mesons~\cite{ParticleDataGroup:2026mpi}.

We fit the finite-volume levels of the $0^+$ and $1^+$ $c\bar s$ sectors at $m_\pi=156$~MeV with $L=2.90$~fm~\cite{Lang:2014yfa} and at $m_\pi=150$~MeV with $L=3.43$, $4.57$~fm~\cite{Bali:2017pdv}.
The lattice levels are given as shifts $\Delta E=E-E_{\rm th}^{\rm lat}$ with respect to the lowest non-interacting threshold of each ensemble, and they are compared with $E_n-E_{\rm th}$, where $E_{\rm th}$ is the corresponding threshold of the Hamiltonian, $m_{D^0}+m_{K^+}$ for $0^+$ and $m_{D^{*0}}+m_{K^+}$ for $1^+$. In this way the offset between the lattice and the model hadron masses cancels to leading order. 
At each volume we use two levels in the $0^+$ sector and three in the $1^+$ sector, i.e.\ $N_{\rm data}=15$ points.
The $2^+$ sector and the experimental masses are not fitted and are left for comparison.
The function minimized is
\begin{equation}
\begin{split}
    \chi^2(g_c,\Lambda',\gamma)&=\sum_{L}\sum_{J^P=0^+,1^+}\sum_{n}\\
    &\quad\left[\frac{E_n^{J^P}(L;g_c,\Lambda',\gamma)-E_{\rm th}-\Delta E_n^{\rm lat}(L)}{\sigma_n^{\rm lat}(L)}\right]^2 ,
\end{split}
    \label{eq:chi2}
\end{equation}
where $E_n^{J^P}$ are the eigenvalues of the finite-volume Hamiltonian~\eqref{eq:HFV} and $\sigma^{\rm lat}$ the lattice uncertainties, taken as symmetric and uncorrelated.
The minimum is found with MINUIT, and the results are given in Table~\ref{tab:fitpars}.

\paragraph{Level assignment.}
The lattice ensembles are isospin symmetric, whereas the $0^+$ Hamiltonian is written in the charge basis with isospin-broken masses.
Its spectrum contains, besides the $I=0$ levels, $I=1$ levels starting at the $D^+K^0$ threshold, which have no lattice counterpart. They are identified from the eigenvectors and discarded.
In the $1^+$ sector the $D$-wave basis state of zero momentum decouples, since both the $D$-wave vertex and the $D$-wave potentials vanish at $k=0$, and produces a level at the $D^*K$ threshold that has no counterpart in a cubic box (there is no $l=2$ state at zero momentum). It is discarded as well.
The levels compared with the data are then the two lowest $I=0$ levels in the $0^+$ sector and the three lowest remaining levels in the $1^+$ sector, as in Refs.~\cite{Yang:2021tvc,Yang:2022vdb}.
In the $0^+$ sector the second level is the lowest $I=0$ $DK$ scattering level, pushed upwards by the bound state. It stays well below the lowest non-interacting $D_s\eta$ level ($\Delta E=158.5$~MeV) at all fitted volumes.
In the $1^+$ sector the two excited levels are the lowest $S$-wave $D^*K$ level, pushed upwards by the $D_{s1}(2460)$, and the level dominated by the $D_{s1}(2536)$ core. They approach each other near $L\simeq3.4$~fm (Fig.~\ref{fig:fitspec}) and are matched to the lattice levels in ascending order.
The $D_{s1}(2536)$ level thus enters the fit, but its bare mass is not a free parameter. Its pole mass is therefore not fitted directly but follows from the fixed bare mass and the fitted parameters.


\section{Numerical results and discussion}
\label{sec:results}

\subsection{Bare states and fit parameters}
\label{sec:res-bare}

The bare $Q\bar s$ cores ($Q=c,b$) of the refitted GI model are listed in Table~\ref{tab:Bare_masses} together with the channels coupled to each of them.
Compared with Ref.~\cite{Yang:2021tvc}, the refit moves the bare $0^+$ core down by $8.4$~MeV ($2405.9\to2397.5$~MeV) and the bare $1^+$ cores up by $9.2$ and $1.6$~MeV ($2511.5\to2520.7$ and $2537.8\to2539.4$~MeV). The $2^+$ core moves by $+1.2$~MeV.
The $1^+$ cores remain dominated by the heavy-quark spin states $\phi_s=|\tfrac12_l\otimes\tfrac12_h\rangle$ and $\phi_d=|\tfrac32_l\otimes\tfrac12_h\rangle$, with a larger admixture than before: the $^1P_1$--$^3P_1$ coefficients of Table~\ref{tab:Bare_masses} give $-0.97\,\phi_s+0.22\,\phi_d$ (lighter core) for charm, compared with $-0.99\,\phi_s+0.13\,\phi_d$ in Ref.~\cite{Yang:2021tvc}. And the heavier core gives $0.22\,\phi_s+0.97\,\phi_d$. Therefore, the lighter (heavier) core  couples mainly to the $S$-wave ($D$-wave) $D^*K$ channel.

\begin{table*}[t]
    \centering
    \begin{tabular}{lcccc}
    \hline \hline
        State & $B(|^{2S+1} L_J\rangle)$ & $m_{\mathcal B}$ [MeV] & $\alpha$ & $L$ \\ \hline
        $D_{s0}^{*+}(2317)$ & $| ^3P_0 \rangle$ & 2397.5 & $\{D^0 K^+, \, D^+ K^0, \, D_s^+ \eta\}$ & $S$ \\
        $D_{s1}^{+}(2460)$ & $0.74| ^1P_1 \rangle - 0.67|^3P_1\rangle$ & 2520.7 & $\{D^{*0} K^+, \, D^{*+} K^0\}$ & $S,D$ \\
        $D_{s1}^{+}(2536)$ & $0.67 | ^1P_1 \rangle + 0.74|^3P_1\rangle$ & 2539.4 & $\{D^{*0} K^+, \, D^{*+} K^0\}$ & $S,D$ \\
        $D_{s2}^{*+}(2573)$ & $| ^3P_2 \rangle$ & 2572.4 & $\{D^0K^+,\,D^+K^0,\,D^{*0} K^+, \, D^{*+} K^0\}$ & $D$ \\
        \hline
        $B_{s0}^{*}$ & $| ^3P_0 \rangle$ & 5776.5 & $\{B^- K^+, \, \bar{B}^0 K^0, \, B_s^0 \eta\}$ & $S$ \\
        $B_{s1}$ (lighter) & $0.78| ^1P_1 \rangle - 0.62|^3P_1\rangle$ & 5825.2 & $\{B^{*-} K^+, \, \bar{B}^{*0} K^0\}$ & $S,D$ \\
        $B_{s1}(5830)$ & $0.62| ^1P_1 \rangle + 0.78|^3P_1\rangle$ & 5833.1 & $\{B^{*-} K^+, \, \bar{B}^{*0} K^0\}$ & $S,D$ \\
        $B_{s2}^{*}(5840)$ & $| ^3P_2 \rangle$ & 5845.0 & $\{B^-K^+,\,\bar B^0K^0,\,B^{*-} K^+, \, \bar{B}^{*0} K^0\}$ & $D$ \\
         \hline \hline
    \end{tabular}
    \caption{Bare $Q\bar{s}$ cores ($B$) of the updated GI model and the two-body channels ($\alpha$) included in the Hamiltonians of the physical $D_s$ and $B_s$ states. $L$ is the orbital angular momentum in the channels $\alpha$. In the finite-volume fit the $1^+$ charge channels are replaced by the isoscalar $D^*K$ channel (Sec.~\ref{sec:fit-channels}).}
    \label{tab:Bare_masses}
\end{table*}

The free parameters $\gamma$, $\Lambda'$ and $g_c$, fitted simultaneously to the $0^+$ and $1^+$ lattice levels of Refs.~\cite{Lang:2014yfa,Bali:2017pdv}, are given in Table~\ref{tab:fitpars} for $\Lambda=0.8$, $1.0$ and $1.2$~GeV.
The fit quality is good for the three cutoffs, $\chi^2/\mathrm{dof}=0.72$--$0.73$.
The pair-creation strength $\gamma$ and the QPC cutoff $\Lambda'$ do not depend on $\Lambda$ within errors, while $g_c$ decreases by $28\%$ from $\Lambda=0.8$ to $1.2$~GeV, compensating the longer range of the form factor, as expected for a scheme parameter whose effect is absorbed by the strength of the interaction kernel.
The coupling $g_c$ is the least constrained parameter: in the three fits its lower MINOS error reaches the lower limit $g_c=1$ of the fit range, and it is strongly anticorrelated with $\gamma$ (correlation coefficient $\simeq-0.87$).
The lattice levels thus fix the strength and range of the $^3P_0$ coupling to the bare core well, whereas they are compatible with a weaker vector-exchange potential than the central values. 

Using Eq.~\eqref{eq:convention}, our parameters at $\Lambda=1$~GeV correspond to $\gamma_{\rm ref}\equiv\sqrt2\,\gamma=10.7^{+1.3}_{-1.0}$, $g_{c,\rm ref}\equiv g_c/2=3.0^{+1.4}_{-2.5}$ and $\Lambda'=0.354^{+0.036}_{-0.032}$~GeV in the normalization of Ref.~\cite{Yang:2021tvc}, to be compared with $\gamma_{\rm ref}=10.3^{+1.1}_{-1.0}$, $g_{c,\rm ref}=4.2^{+2.2}_{-3.1}$ and $\Lambda'=0.323^{+0.033}_{-0.031}$~GeV found there.
The three parameters are consistent within the uncertainties. The remaining differences reflect the new bare wave functions, which enter the overlaps $I_{\alpha B}$, the $D_s\eta$ channel and the isospin splitting of the $DK$ thresholds.
No parameter is refitted in the bottom sector: heavy-quark flavor symmetry fixes $\gamma$, $\Lambda'$, $g_c$ and $\Lambda$ to their charm values, and the $B_s$ results below are predictions.

\begin{table*}[t]
    \centering
    \begin{tabular}{ccccc}
    \hline \hline
    $\Lambda$ [GeV] & $g_c$ & $\Lambda'$ [GeV] & $\gamma$ & $\chi^2/\mathrm{dof}$ \\ \hline
    0.8 & $7.1^{+4.0}_{-6.0}\,{}^\dagger$ & $0.354^{+0.036}_{-0.033}$ & $7.5^{+0.9}_{-0.7}$ & 0.72 \\
    1.0 & $5.9^{+2.8}_{-4.9}\,{}^\dagger$ & $0.354^{+0.036}_{-0.032}$ & $7.5^{+0.9}_{-0.7}$ & 0.73 \\
    1.2 & $5.1^{+2.3}_{-4.1}\,{}^\dagger$ & $0.355^{+0.036}_{-0.032}$ & $7.6^{+0.8}_{-0.6}$ & 0.73 \\
    \hline \hline
    \end{tabular}
    \caption{Fitted parameters for the three cutoffs $\Lambda$ of the form factor (MINOS errors, $\Delta\chi^2=1$, $\mathrm{dof}=12$). $\gamma$ and $g_c$ are in the charge-basis normalization of Sec.~\ref{sec:fit-channels}; Eq.~\eqref{eq:convention} converts them to that of Ref.~\cite{Yang:2021tvc}. $^\dagger$The lower error of $g_c$ reaches the lower limit $g_c=1$ of the fit range. 
    }
    \label{tab:fitpars}
\end{table*}

\subsection{Finite-volume spectrum}
\label{sec:res-FV}

\begin{figure*}[t]
    \centering
    \IfFileExists{spec-lattice-new.pdf}{\includegraphics[width=0.7\linewidth]{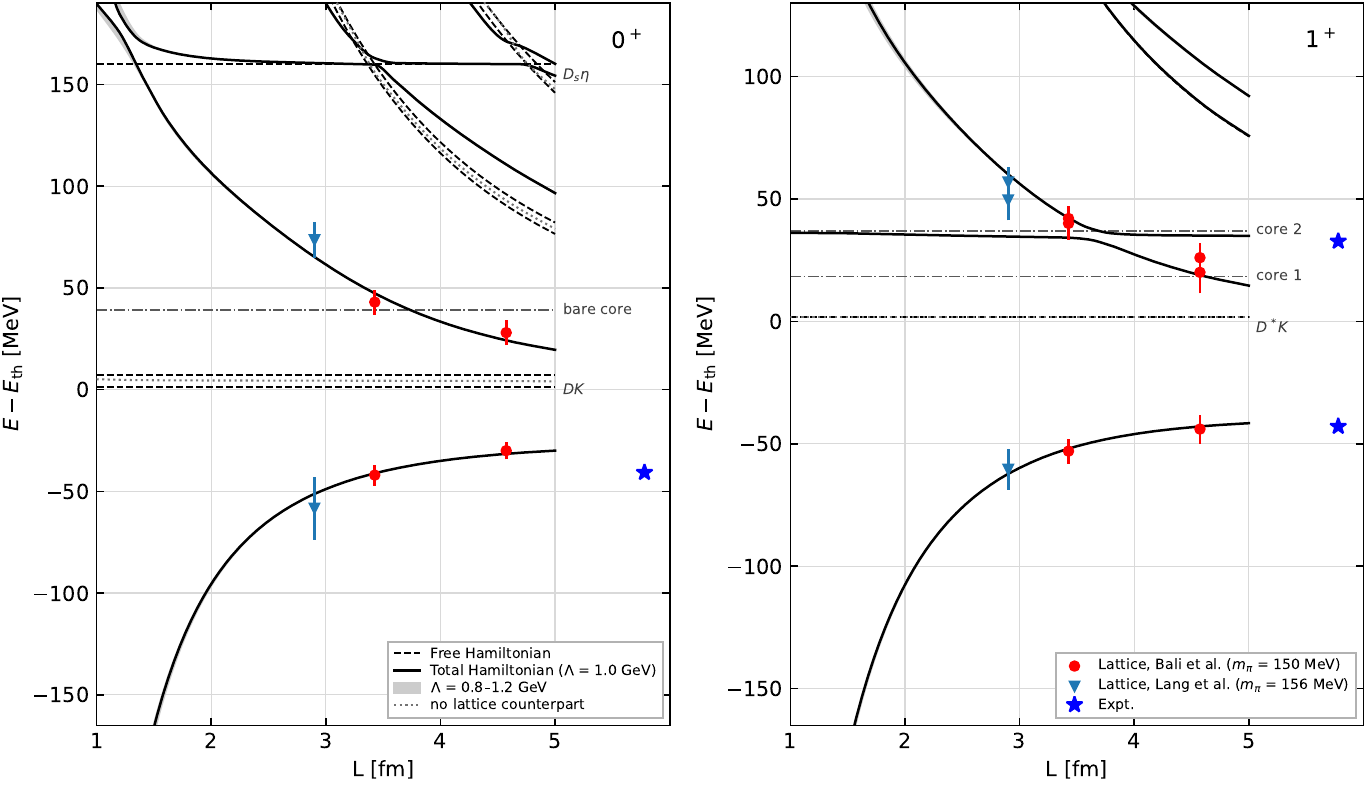}}{\fbox{\parbox{0.9\linewidth}{\centering spec\_lattice.png}}}
    \caption{Finite-volume levels of the $0^+$ (left) and $1^+$ (right) $c\bar s$ sectors as a function of $L$, relative to the lowest threshold of the Hamiltonian, $m_{D}+m_{K}$ and $m_{D^{*}}+m_K$, respectively. Solid lines: NPHF levels for $\Lambda=1.0$~GeV; band: variation for $\Lambda=0.8$--$1.2$~GeV. Dotted lines: levels without lattice counterpart ($I=1$ levels of the $0^+$ Hamiltonian). Dashed lines: non-interacting levels; dash-dotted lines: bare cores. Lattice data: Bali \emph{et al.}~\cite{Bali:2017pdv} ($m_\pi=150$~MeV, circles) and Lang \emph{et al.}~\cite{Lang:2014yfa} ($m_\pi=156$~MeV, triangles); all the levels shown enter the fit.}
    \label{fig:fitspec}
\end{figure*}

Figure~\ref{fig:fitspec} shows the finite-volume levels of the $0^+$ and $1^+$ sectors between $1$ and $5$~fm, together with the lattice data of Refs.~\cite{Lang:2014yfa,Bali:2017pdv}.
The band shows the variation between $\Lambda=0.8$ and $1.2$~GeV, which is small compared with the lattice uncertainties, consistent with the cutoff independence of the pole positions discussed below.

In the $0^+$ sector the lowest level is the $D_{s0}^*(2317)$, at $\Delta E=\,-51.2$, $-41.1$ and $-31.5$~MeV for $L=2.90$, $3.43$ and $4.57$~fm, approaching the infinite-volume binding of $28.2$~MeV from below.
The next $I=0$ level is the lowest $DK$ scattering state, pushed upwards by the bound state. It crosses the energy of the bare core ($\Delta E=+37.7$~MeV) near $L\simeq3.8$~fm without a visible avoided crossing, since the strength of the bare state is carried mainly by the bound state.
The $n=1$ $DK$ level reaches the $D_s\eta$ threshold ($\Delta E=158.5$~MeV) near $L\simeq3.45$~fm, where it shows a narrow avoided crossing with the lowest $D_s\eta$ level.
This is where the $D_s\eta$ channel could be tested most directly by lattice calculations of the coupled $DK$--$D_s\eta$ system. The gap is found to be 2.80 MeV. 
In the $1^+$ sector the flat level of the $D_{s1}(2536)$ and the lowest $S$-wave $D^*K$ level, pushed upwards by the $D_{s1}(2460)$, have an avoided crossing near $L\simeq3.68$~fm, which produces the pair of nearby levels seen in the data at $L=3.43$~fm and already discussed in Ref.~\cite{Yang:2021tvc}.

\subsection{Pole masses and composition of the charmed-strange states}
\label{sec:res-poles}
The bound-state poles are obtained in two independent ways: as the zeros of $E-m_{\mathcal B}-\Sigma(E)$ in the single-core $0^+$ and $2^+$ sectors, or of $\det[E-m_{\mathcal B}-\Sigma(E)]$ in the two-core $1^+$ sector, and as the real eigenvalues of the complex-scaled Hamiltonian of Sec.~\ref{sec:CSM} in all three \(J^P\) sectors. The two determinations agree within $0.1$~MeV.
Table~\ref{tab:pole_masses1.0} collects the poles of the infinite-volume $T$ matrix on or close to the real axis for $\Lambda=1.0$~GeV, together with the bare-core probability $P(Q\bar s)$ of the corresponding eigenstate of the finite-volume Hamiltonian at $L=4.57$~fm, the results of Refs.~\cite{Yang:2021tvc,Yang:2022vdb} and the experimental masses. The cutoff dependence is weak: between $\Lambda=0.8$ and $1.2$~GeV the pole masses change by at most $0.5$~MeV.

\begin{table*}[t]
    \centering
    \begin{tabular}{lcccc}
    \hline \hline
         & $P(Q\bar{s})$ [\%] & This work & Previous NPHF & Exp. \\ \hline
        $D_{s0}^{*+}(2317)$ & 42.8 & 2331.6 & 2338.9~\cite{Yang:2021tvc} & $2317.8\pm0.5$ \\
        $D_{s1}^{+}(2460)$ & 52.5 & 2462.9 & 2459.4~\cite{Yang:2021tvc} & $2459.5\pm0.6$ \\
        $D_{s1}^{+}(2536)$ & 98.1 & 2537.2 & 2536.6~\cite{Yang:2021tvc} & $2535.11\pm0.06$ \\
        $D_{s2}^{*+}(2573)$ & 94.4 & 2570.6 & 2570.2~\cite{Yang:2021tvc} & $2569.1\pm0.8$ \\ \hline
        $B_{s0}^{*}$ & 58.5 & 5721.2 & 5730.2~\cite{Yang:2022vdb} & $5698.9\pm1.5_{\rm stat}\pm0.6_{\rm syst}$\,$^{a}$ \\
        $B_{s1}$ (lighter) & 60.6 & 5772.8 & 5769.6~\cite{Yang:2022vdb} & --- \\
        $B_{s1}(5830)$ & 98.6 & 5831.5 & --- & $5828.73\pm0.20$ \\
        $B_{s2}^{*}(5840)$ & 86.5 & 5843.5 & --- & $5839.88\pm0.12$ \\
         \hline \hline
    \end{tabular}
    \caption{Pole masses (MeV) of the infinite-volume $T$ matrix for $\Lambda=1.0$~GeV. They agree with the complex-scaling values of Table~\ref{tab:CSMsummary} within $0.1$~MeV, the difference coming from the discretizations of the two calculations (Sec.~\ref{sec:res-poles}). $P(Q\bar s)$ is the bare-core probability of the eigenstate of the finite-volume Hamiltonian at $L=4.57$~fm, the largest lattice volume, summed over the two cores in the $1^+$ sector; it is not an infinite-volume quantity. Experimental masses from Ref.~\cite{ParticleDataGroup:2026mpi}. $^{a}$\,Narrow state observed by LHCb in $B_s^0\pi^0$~\cite{LHCb:2026knl}, $J^P$ not yet determined.}
    \label{tab:pole_masses1.0}
\end{table*}

\paragraph{The $D_{s0}^*(2317)$.}
With the channels $D^0K^+$, $D^+K^0$ and $D_s^+\eta$ the pole is a bound state, on the physical sheet of all channels, at $2331.9$, $2331.6$ and $2331.5$~MeV for $\Lambda=0.8$, $1.0$ and $1.2$~GeV, i.e.\ $28.2$~MeV below the $D^0K^+$ threshold of the model for $\Lambda=1.0$~GeV.
The pole is $13.8$~MeV above the experimental mass and $7.3$~MeV below the $DK$-only result of Ref.~\cite{Yang:2021tvc}.
As in that work, the remaining offset originates in the lattice input, whose $0^+$ levels at $m_\pi\simeq150$--$156$~MeV lie above the physical spectrum, an effect attributed by the lattice groups to discretization~\cite{Bali:2017pdv,Lang:2014yfa}.

At $\Lambda=1.0$~GeV and $L=4.57$~fm the eigenvector of the $0^+$ finite-volume Hamiltonian gives $P(c\bar s)=42.8\%$, i.e.\ a total two-meson probability of $57.2\%$, distributed as
\begin{equation}
    X_{D^0K^+}=31.8\%,\qquad X_{D^+K^0}=24.4\%,\qquad X_{D_s^+\eta}=1.0\% .
    \label{eq:compDs0}
\end{equation}
The composition is stable over the cutoff range, from $P(c\bar s)=42.2\%$, $X_{D^0K^+}=32.2\%$, $X_{D^+K^0}=24.6\%$, $X_{D_s^+\eta}=1.0\%$ ($\Lambda=0.8$~GeV) to $P(c\bar s)=43.3\%$, $X_{D^0K^+}=31.5\%$, $X_{D^+K^0}=24.2\%$, $X_{D_s^+\eta}=1.0\%$ ($\Lambda=1.2$~GeV).
In infinite volume, Eq.~\eqref{eq:Xinf} gives, at $\Lambda=1.0$~GeV,
\begin{equation}
\begin{split}
    Z&=51.4\%,\qquad X_{D^0K^+}=25.8\%,\\
    X_{D^+K^0}&=21.7\%,\qquad X_{D_s^+\eta}=1.2\%,
\end{split}
\end{equation}
with $Z=50.9\%$ and $51.8\%$ for $\Lambda=0.8$ and $1.2$~GeV.
The bare-core probability is $8.6$ percentage points larger than in the box: at $L=4.57$~fm, with $\kappa L=3.4$--$3.8$, the periodic images of the $DK$ tail still enhance the two-meson normalization, so the finite-volume probabilities are those of the lattice volume rather than of the physical state.
The $D_{s0}^*(2317)$ is therefore an almost equal mixture of a compact $c\bar s$ core and a $DK$ component, somewhat more compact than in Ref.~\cite{Yang:2021tvc}, $P(c\bar s)\simeq32\%$. The $DK$ probability is compatible with $P(DK)=(67\pm14)\%$ of Ref.~\cite{MartinezTorres:2014kpc} at the $1.4\sigma$ level.

The difference between $X_{D^0K^+}$ and $X_{D^+K^0}$ is an isospin-breaking effect of the thresholds rather than of the dynamics: the two vertices are equal at the same momentum and the zero-momentum residues agree (Sec.~\ref{sec:res-couplings}), but the $D^0K^+$ channel lies closer to its threshold. With $\kappa_\alpha\equiv\sqrt{-p_\alpha^2(E_0)}>0$, the binding momenta are $\kappa_{D^0K^+}=0.147$ and $\kappa_{D^+K^0}=0.162$~GeV. In infinite volume this gives $X_{D^0K^+}/X_{D^+K^0}=1.19$, between the value $\kappa_{D^+K^0}/\kappa_{D^0K^+}=1.10$ expected for a shallow bound state with equal couplings---a limit that the $28$~MeV binding is too large to reach---and the ratio $1.30$ in the box, where the longer tail of the more weakly bound $D^0K^+$ component is enhanced most by the periodic images. The smallness of $X_{D_s\eta}$ is kinematic: the pole lies $187$~MeV below the $D_s\eta$ threshold, so that this channel is far off shell, $p_0^2=-0.142$~GeV$^2$ against $-0.022$~GeV$^2$ for $D^0K^+$.

\paragraph{Channel-space dependence.}
To separate the effects of the $D_s\eta$ channel and of the isospin splitting of the $DK$ thresholds, we repeat the fit with two reduced $0^+$ Hamiltonians, keeping the $1^+$ sector unchanged: (a) without the $D_s\eta$ channel, i.e.\ with $D^0K^+$ and $D^+K^0$ only, and (b) with a single isoscalar $DK$ channel, Eq.~\eqref{eq:DKI0}, obtained as the isospin-limit projection of (a), with the potential of Eq.~\eqref{eq:VI0}.
In variant (b) the lattice levels are referred to the averaged $DK$ threshold of the model, $2362.9$~MeV, so that $\gamma$, $\Lambda'$ and $g_c$ have the same meaning in the three fits.
The three parameters are refitted in each case for $\Lambda=1.0$~GeV.

Removing the $D_s\eta$ channel raises the pole by $1.7$~MeV (Table~\ref{tab:variants}), to $2333.3$~MeV, and replacing the two charged $DK$ channels by a single isoscalar one raises it by a further $3.5$~MeV, to $2336.8$~MeV.
The second shift is almost entirely kinematical: $3.0$~MeV of it is the difference between the averaged and the $D^0K^+$ thresholds, and the binding energy changes by only $0.5$~MeV ($26.6$ and $26.1$~MeV with respect to the respective lowest thresholds).
In the charge basis the state is bound with respect to the lowest, $D^0K^+$, threshold, as the physical state is, and an isospin-averaged channel misplaces its mass by about the half-splitting of the thresholds.
Together the two effects account for $5.2$ of the $7.3$~MeV between the present result and the $DK$-only result of Ref.~\cite{Yang:2021tvc}. The isospin-averaged variant, whose channel space is that of Ref.~\cite{Yang:2021tvc}, differs from it by $2.1$~MeV, which measures the combined effect of the refitted quark model.
The $D_s\eta$ channel also increases the bare-core probability, from $38.5\%$ to $42.8\%$, mainly through the readjustment of the parameters: without $D_s\eta$ the fit prefers a stronger vector-exchange potential, $g_c=9.5$ instead of $5.9$, within the large uncertainty of $g_c$ (Table~\ref{tab:fitpars}).

\begin{table*}[t]
    \centering
    \begin{tabular}{lccc}
    \hline \hline
    $0^+$ channels & $[D^0K^+,\,D^+K^0,\,D_s^+\eta]$ & $[D^0K^+,\,D^+K^0]$ & $DK$ ($I=0$) \\ \hline
    $g_c$                    & 5.91 & 9.45 & 7.99 \\
    $\Lambda'$ [GeV]         & 0.354 & 0.347 & 0.331 \\
    $\gamma$                 & 7.54 & 7.10 & 7.33 \\
    $\chi^2/\mathrm{dof}$    & 0.73 & 0.72 & 0.81 \\ \hline
    $M_{D_{s0}^*}$           & 2331.6 & 2333.3 & 2336.8 \\
    $B_{D_{s0}^*}$           & 28.2 & 26.6 & 26.1 \\
    $P(c\bar s)$ [\%]        & 42.8 & 38.5 & 38.6 \\
    $M_{D_{s1}(2460)}$       & 2462.9 & 2461.6 & 2464.6 \\ \hline
    $M_{B_{s0}^*}$           & 5721.2 & 5723.6 & 5726.9 \\
    $B_{B_{s0}^*}$           & 49.6 & 47.2 & 46.7 \\
    $P(b\bar s)$ [\%]        & 58.5 & 54.9 & 56.2 \\
    $M_{B_{s1}}$ (lighter)   & 5772.8 & 5771.6 & 5774.8 \\
    \hline \hline
    \end{tabular}
    \caption{Fits ($\Lambda=1.0$~GeV) with the full and with reduced $0^+$ channel spaces (Sec.~\ref{sec:res-poles}). The $1^+$ Hamiltonian is the same in the three fits, and the bottom sector uses the corresponding $\bar BK$ channel spaces. Masses $M$ and binding energies $B$ in MeV. $B$ is referred to the lowest threshold of the model, $D^0K^+$ ($B^-K^+$), except for the isospin-averaged variant, where it is referred to the averaged $DK$ ($\bar BK$) threshold, $3.0$ ($2.8$)~MeV higher. $P(Q\bar s)$ is the bare-core probability of the $0^+$ ground state at $L=4.57$~fm.}
    \label{tab:variants}
\end{table*}

\paragraph{The $1^+$ and $2^+$ states.}
For the other three $D_s$ states the picture of Ref.~\cite{Yang:2021tvc} is confirmed: $D_{s1}(2460)$ is a mixture of a bare core and $S$-wave $D^*K$, whereas $D_{s1}(2536)$ and $D_{s2}^*(2573)$ are almost pure $c\bar s$ states, $P(c\bar s)\simeq94$--$98\%$, because their $D$-wave couplings vanish at threshold.
At $L=4.57$~fm the $D_{s1}(2460)$ has $P(c\bar s)=52.5\%$, $51.2\%$ from the lighter core and $1.4\%$ from the heavier one, and $X_{D^{*0}K^+}=26.1\%$, $X_{D^{*+}K^0}=21.4\%$ in the $S$ wave, with a negligible $D$-wave component.
The three poles are $3.4$, $2.1$ and $1.5$~MeV above the experimental masses, to be compared with $-0.1$, $+1.5$ and $+1.1$~MeV in Ref.~\cite{Yang:2021tvc}.
The small upward offsets of $D_{s1}(2536)$ and $D_{s2}^*(2573)$ follow the upward shift of the bare masses of the updated quark model, which the fit, driven by the $S$-wave levels, cannot absorb. They are within the accuracy expected from a GI-type spectrum.

The reduced fits change these states only through the readjusted parameters, since the $1^+$ and $2^+$ Hamiltonians are the same in the three fits.
The $D_{s1}(2460)$ moves by $-1.3$ and $+1.7$~MeV, and its bare-core probability decreases from $52.5\%$ to $49.0$--$49.5\%$, while the $D_{s1}(2536)$ ($2537.2$--$2537.6$~MeV) and the $D_{s2}^*(2573)$ ($2570.6$--$2571.1$~MeV, $\Gamma=1.7$--$2.1$~MeV) change by less than $0.6$~MeV.
These shifts set the scale of the parameter-induced effects and show that the $1.7$~MeV attributed to the $D_s\eta$ channel in the $0^+$ sector is comparable to the systematic uncertainty from the readjustment of the parameters; its sign is, however, the same in the bottom sector (Sec.~\ref{sec:res-Bs}).

\subsection{The bottom-strange partners}
\label{sec:res-Bs}

\paragraph{The $B_{s0}^*$.}
With the parameters fixed in the charm sector, the $B_{s0}^*$ pole lies at $5721.5$, $5721.2$ and $5721.0$~MeV for $\Lambda=0.8$, $1.0$ and $1.2$~GeV, $49.6$~MeV below the $B^-K^+$ threshold of the model ($5770.8$~MeV) for $\Lambda=1.0$~GeV.
Compared with Ref.~\cite{Yang:2022vdb}, where $M_{B_{s0}^*}=5730.2^{+2.4}_{-1.5}$~MeV, it is now $9.0$~MeV lighter; the difference comes from the new bare masses, from the isospin-resolved $\bar BK$ channels and from the $\bar{B}_s\eta$ channel.

At $L=4.57$~fm the composition is
\begin{equation}
\begin{split}
    P(b\bar s)&=58.5\%,\qquad X_{B^-K^+}=21.6\%,\\
    X_{\bar{B}^0K^0}&=18.8\%,\qquad X_{B_s^0\eta}=1.2\%,
\end{split}
    \label{eq:compBs0}
\end{equation}
stable over the cutoff range, from $P(b\bar s)=58.1\%$, $X_{B^-K^+}=21.8\%$, $X_{\bar B^0K^0}=18.9\%$, $X_{B_s^0\eta}=1.2\%$ ($\Lambda=0.8$~GeV) to $P(b\bar s)=58.9\%$, $X_{B^-K^+}=21.4\%$, $X_{\bar B^0K^0}=18.6\%$, $X_{B_s^0\eta}=1.1\%$ ($\Lambda=1.2$~GeV).
In infinite volume, Eq.~\eqref{eq:Xinf} gives $Z=62.4\%$, $X_{B^-K^+}=19.2\%$, $X_{\bar B^0K^0}=17.3\%$ and $X_{B_s^0\eta}=1.1\%$ at $\Lambda=1.0$~GeV ($Z=62.1$--$62.7\%$ over the cutoff range). The finite-volume effect, $3.9$ percentage points, is smaller than in the charm sector because the state is more deeply bound in units of the box size, $\kappa L\simeq4.8$.\\

The $B_{s0}^*$ is less molecular than the $D_{s0}^*(2317)$ because the bare $b\bar s$ core lies only $5.7$~MeV above the $B^-K^+$ threshold, whereas the bare $c\bar s$ core lies $37.7$~MeV above the $D^0K^+$ one.
As in the charm sector, the $\bar{B}_s\eta$ probability is small because the $\bar{B}_s\eta$ threshold ($5911.1$~MeV) lies $190$~MeV above the pole, compared with $187$~MeV for $D_s\eta$.

\paragraph{Channel-space dependence.}
The channel-space dependence follows the charm pattern (Table~\ref{tab:variants}).
Without the $\bar{B}_s\eta$ channel the $B_{s0}^*$ moves up by $2.4$~MeV, to $5723.6$~MeV, and with a single isoscalar $\bar BK$ channel by a further $3.3$~MeV, to $5726.9$~MeV, of which $2.8$~MeV is the shift of the threshold. The binding energy changes from $47.2$ to $46.7$~MeV.
The $\bar{B}_s\eta$ effect is slightly larger than the $D_s\eta$ one ($1.7$~MeV) and has the same sign.
The isospin-averaged variant, with the channel space of Ref.~\cite{Yang:2022vdb}, lies $3.3$~MeV below the $5730.2$~MeV found there.

\paragraph{The $1^+$ and $2^+$ states.}
The lighter $B_{s1}$ lies at $5772.7$--$5773.0$~MeV, $51.4$~MeV below the $B^{*-}K^+$ threshold, with $P(b\bar s)=60.6\%$ ($57.1\%$ from the lighter core and $3.5\%$ from the heavier one), $X_{B^{*-}K^+}=21.1\%$ and $X_{\bar B^{*0}K^0}=18.4\%$ at $L=4.57$~fm.
The splitting $M_{B_{s1}}-M_{B_{s0}^*}=51.6$~MeV is close to $m_{\bar B^*}-m_{\bar B}=53.4$~MeV, as expected for a $j_l=\frac12$ doublet in the heavy-quark limit.
Compared with $M_{B_{s1}}=5769.6^{+2.4}_{-1.6}$~MeV of Ref.~\cite{Yang:2022vdb}, it is $3.2$~MeV heavier, mainly because of the new bare masses and mixing angles.
The two heavier states, $B_{s1}(5830)$ and $B_{s2}^*(5840)$, lie $2.8$ and $3.6$~MeV above the measured masses and have $P(b\bar s)\simeq87$--$99\%$.
In the reduced fits the lighter $B_{s1}$ moves by $-1.2$ and $+2.0$~MeV, and $B_{s1}(5830)$ and $B_{s2}^*(5840)$ by less than $0.5$~MeV, as in the charm sector.

\paragraph{Comparison with the LHCb state.}
Very recently the LHCb Collaboration has observed a narrow peak in the $B_s^0\pi^0$ mass spectrum, with a global significance above $7\sigma$, at $5698.9\pm1.5\pm0.6$~MeV and with a width below $9.8$~MeV at $90\%$ confidence level~\cite{LHCb:2026knl}.
Its spin and parity have not been measured.
A narrow state about $74$~MeV below the $B^-K^+$ threshold, decaying only through the isospin-violating $B_s\pi^0$ mode, is what is expected for the $B_{s0}^*$, and this identification has been studied in a lattice-constrained chiral unitary analysis~\cite{Albaladejo:2026yfz}.
If the state is the $B_{s0}^*$, our prediction lies $22.3$~MeV above it.
This is the bottom analogue of the $13.8$~MeV offset found for the $D_{s0}^*(2317)$: with respect to the thresholds, the model gives $49.6$ of the $74.2$~MeV binding in the bottom sector ($67\%$) and $28.2$ of the $40.7$~MeV binding in the charm sector ($69\%$; the experimental bindings are referred to the physical thresholds).
A common fractional shortfall is what one expects if the missing binding originates in the lattice input of the charm-sector fit, and the LHCb state is therefore consistent with the heavy-quark-flavor extrapolation of the charm-sector Hamiltonian.
The determination of its quantum numbers, and the search for its $1^+$ partner, predicted here $51.6$~MeV higher, would make this comparison quantitative.

\subsection{Second poles from complex scaling}
\label{sec:res-CSM}

The resulting eigenvalues for the three cutoffs are collected in Table~\ref{tab:CSMsummary}.
Besides the real states already discussed, each sector shows one additional isolated complex eigenvalue.
Its width is nearly $\Lambda$ independent (it changes by at most $3\%$ over the three cutoffs), while its real part moves upwards by $8.6$--$8.9$~MeV between $\Lambda=0.8$ and $1.2$~GeV in all four sectors.

\begin{table*}[t]
    \centering
    \begin{tabular}{l  ccc ccc}
    \hline \hline
    & \multicolumn{3}{c}{Bound: $M$ [MeV]} & \multicolumn{3}{c}{Second pole: $M - i\Gamma/2$ [MeV]} \\
    $\Lambda$ [GeV] & 0.8 & 1.0 & 1.2 & 0.8 & 1.0 & 1.2 \\ \hline
    $c\bar s(0^+)$ & 2331.9 & 2331.6 & 2331.5 & $2487.6-61.0i$ & $2492.7-60.6i$ & $2496.5-61.4i$ \\
    $c\bar s(1^+)$ & 2463.1 & 2462.9 & 2462.8 & $2626.6-63.8i$ & $2631.5-64.0i$ & $2635.2-65.2i$ \\
                   & $2537.2$ & $2537.2$ & $2537.2$ & & & \\
    $b\bar s(0^+)$ & 5721.5 & 5721.2 & 5721.0 & $5883.4-54.8i$ & $5888.3-53.5i$ & $5892.2-53.7i$ \\
    $b\bar s(1^+)$ & 5772.9 & 5772.7 & 5772.6 & $5939.0-56.2i$ & $5943.8-55.8i$ & $5947.7-56.5i$ \\
                   & $5831.5$ & $5831.5$ & $5831.4$ & & & \\
    \hline \hline
    \end{tabular}
    \caption{Complex-scaled eigenvalues of the $0^+$ and $1^+$ sectors. The states at $\simeq2537$ ($5831$)~MeV lie above the $D^*K$ ($\bar B^*K$) thresholds. Widths are $\Gamma=-2\,{\rm Im}\,E$. 
    }
    \label{tab:CSMsummary}
\end{table*}

\paragraph{Position.}
In the charm $0^+$ sector the second pole lies at $M\simeq2493$~MeV with $\Gamma\simeq121$--$123$~MeV, $127$--$133$~MeV above the two $DK$ thresholds and $26$~MeV below the $D_s\eta$ threshold ($\Lambda=1.0$~GeV), i.e.\ on the sheet that is unphysical for both $DK$ channels and physical for $D_s\eta$.
The $b\bar s$ pole at $5888$~MeV, with $\Gamma\simeq107$--$110$~MeV, lies on the corresponding sheet, $118$~MeV above the $B^-K^+$ threshold and $23$~MeV below the $\bar{B}_s\eta$ threshold.
In the $1^+$ sector, which has no $\eta$ channel, the second poles lie $130$~MeV ($c\bar s$, $D^{*0}K^+$) and $120$~MeV ($b\bar s$, $B^{*-}K^+$) above the lowest threshold, with $\Gamma\simeq127$--$130$ and $112$--$113$~MeV.
Their separation from the bound states is $\Delta M=161$ and $167$~MeV in the $0^+$ sector and $169$ and $171$~MeV in the $1^+$ sector, for charm and bottom respectively.
 
In energy the four poles look different: the bottom ones are narrower and closer to their thresholds.
They become comparable when expressed through the on-shell momentum of the lowest channel at the pole, $p_0=\lambda^{1/2}(E_0^2,m_{\alpha1}^2,m_{\alpha2}^2)/2E_0$, the variable in which the Hamiltonian is written.
Taking the root with ${\rm Re}\,p_0>0$ and ${\rm Im}\,p_0<0$, which places the pole on the unphysical sheet of that channel, and the hadron masses of the model, we find for $\Lambda=1$~GeV
\begin{equation}
\begin{split}
    p_0={}&(0.342-0.080i),\ (0.348-0.083i),\\
    &(0.342-0.086i),\ (0.352-0.086i)~\text{GeV}
\end{split}
    \label{eq:p0second}
\end{equation}
for the $c\bar s(0^+)$, $b\bar s(0^+)$, $c\bar s(1^+)$ and $b\bar s(1^+)$ poles, respectively.
The four poles thus lie at the same complex momentum within a few percent, although the reduced masses of the channels differ by $16\%$ between charm and bottom.
The real part of $p_0$ fixes the mass and the imaginary part the width. The leading relations are $M\simeq E_\alpha({\rm Re}\,p_0)$ and $\Gamma/2\simeq v\,|{\rm Im}\,p_0|$, with $v$ the relative velocity of the two mesons. Including the $O(p_i^2)$ correction of App.~\ref{app:kinematics}, they reproduce the four poles within $0.3$~MeV (Table~\ref{tab:p0kin}).
At a common $p_0$ the heavier system has a smaller excitation energy, $E_0-W_\alpha\simeq p_0^2/2\mu$, and a smaller velocity, hence the closer and narrower bottom poles: the ratio of the excitation energies above threshold, $117.5/132.8=0.88$, follows $\mu_{DK}/\mu_{\bar BK}=0.87$.
The larger binding of the bottom bound states ($49.6$ vs $28.2$~MeV for $0^+$) compensates the smaller excitation, so that $\Delta M$ is nearly equal in the two sectors, within $6$~MeV.
 
\begin{figure}[t]
    \centering
    \includegraphics[width=\linewidth]{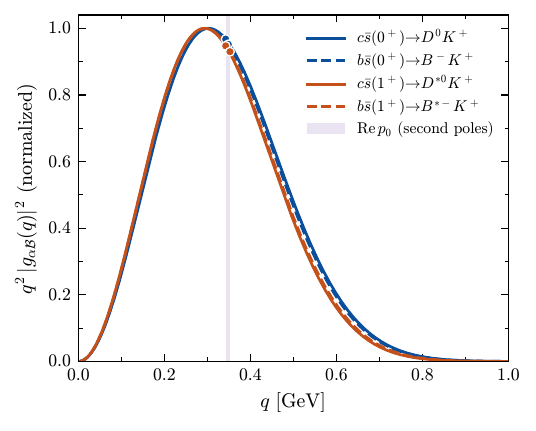}
    \caption{Momentum distribution $q^2|g_{\alpha\mathcal B}(q)|^2$ of the $S$-wave $^3P_0$ coupling of the bare $0^+$ and lighter $1^+$ cores to the lowest channel, for $\Lambda'=0.354$~GeV, normalized to unit maximum. Solid: charm; dashed: bottom. The dots and the gray band mark ${\rm Re}\,p_0$ of the second poles, Eq.~\eqref{eq:p0second}.}
    \label{fig:density}
\end{figure}

\paragraph{Origin of the common momentum.}
The momentum scale is set by the coupling of the bare core to the continuum.
In the self-energy shown in Eq.~\eqref{eq:selfenergy}, each momentum shell enters with the weight $q^2|g_{\alpha \mathcal B}(q)|^2$, which also gives the decay width of the bare state, $\Gamma_{\mathcal B}(E)=2\pi\,q^2|g_{\alpha \mathcal B}(q)|^2\,dq/dE$ at $q=p_\alpha(E)$.
With the full harmonic-oscillator overlaps and the fitted $\Lambda'=0.354$~GeV, this distribution has nearly the same shape in the four sectors (Fig.~\ref{fig:density}), because the overlaps are controlled by the light degrees of freedom. It peaks at $q\simeq0.30$~GeV, exceeds half its maximum between $q\simeq0.14$ and $0.49$~GeV, and is skewed towards large momenta, with a mean $\langle q\rangle\simeq0.34$~GeV.
The second poles lie at ${\rm Re}\,p_0\simeq0.34$--$0.35$~GeV, i.e.\ at this mean momentum rather than at the peak of the distribution.
 
To see which ingredient fixes this position we switched off the vector-exchange potential, $g_c=0$, keeping the fitted $^3P_0$ vertex, and varied $\Lambda'$ (Table~\ref{tab:gc0}).
At the fitted $\Lambda'$ the second pole moves only from ${\rm Re}\,p_0=0.342$ to $0.346$~GeV, while its width almost doubles and the $D_{s0}^*(2317)$ loses $11.5$~MeV of binding: the attractive $DK$ potential shapes the width of the second pole and the binding of the first one, but not the position of the second.
Varying $\Lambda'$ from $0.305$ to $0.45$~GeV moves ${\rm Re}\,p_0$ from $0.318$ to $0.396$~GeV, following $\langle q\rangle$ to within $0.015$~GeV.
The position of the second pole is therefore a property of the bare core and of its $^3P_0$ coupling. 

\begin{table*}[t]
    \centering
    \begin{tabular}{lcccc}
    \hline \hline
    $\Lambda'$ [GeV] & $q_{\max}$ [GeV] & $\langle q\rangle$ [GeV] & ${\rm Re}\,p_0$ [GeV] & $M-i\Gamma/2$ [MeV] \\ \hline
    \multicolumn{5}{l}{$g_c=0$} \\
    0.305 & 0.271 & 0.304 & 0.318 & $2469.1-82.2i$ \\
    0.354 & 0.303 & 0.339 & 0.346 & $2485.5-107.4i$ \\
    0.400 & 0.330 & 0.369 & 0.371 & $2500.4-130.5i$ \\
    0.450 & 0.356 & 0.396 & 0.396 & $2516.3-154.9i$ \\ \hline
    \multicolumn{5}{l}{full model, $g_c=5.91$} \\
    0.354 & 0.303 & 0.339 & 0.342 & $2492.7-60.6i$ \\
    \hline \hline
    \end{tabular}
    \caption{Second pole of the charm $0^+$ sector with the vector-exchange potential switched off ($g_c=0$), for several values of the $^3P_0$ cutoff $\Lambda'$ at the fitted $\gamma=7.54$, compared with the full model. $q_{\max}$ and $\langle q\rangle$ are the maximum and the mean of the distribution $q^2|g_{D^0K^+B}(q)|^2$ of Fig.~\ref{fig:density}. For $g_c=0$ the bound state lies at $2343.0$~MeV ($\Lambda'=0.354$~GeV), against $2331.6$~MeV in the full model.}
    \label{tab:gc0}
\end{table*}

\paragraph{Interpretation.}
Pole trajectories as a function of the $^3P_0$ strength $\gamma$, at fixed $g_c$, $\Lambda$ and $\Lambda'$, are obtained by continuation in $\gamma$.
Below threshold the bound state becomes a virtual state, with purely imaginary on-shell momentum.
For this branch every momentum integral of a channel $\alpha$ on its unphysical sheet is continued explicitly, by integrating along a ray $\mathcal C$ in the complex momentum plane, $q=x\,e^{-i\phi}$, on the physical sheet and adding the on-shell residue as an additional node,
\begin{equation}
\int_0^\infty\!dq\,\frac{q^2 f_\alpha(q)}{E-E_\alpha(q)}\;\longrightarrow\;
\int_{\mathcal C}\!dq\,\frac{q^2 f_\alpha(q)}{E-E_\alpha(q)}-2\pi i\,\varrho_\alpha^{\rm II}(E)\,f_\alpha(p_\alpha^{\rm II}),
\label{eq:sheetII}
\end{equation}
where $E_\alpha(q)=\omega_{\alpha1}(q)+\omega_{\alpha2}(q)$, $p_\alpha^{\rm II}$ is the on-shell momentum of channel $\alpha$ with ${\rm Im}\,p_\alpha^{\rm II}<0$, and $\varrho_\alpha^{\rm II}(E)$ is the phase space $\varrho_\alpha(E)$ of Eq.~\eqref{eq:Smatrix} evaluated at $p_\alpha^{\rm II}$.
The same node enters the self-energy $\Sigma(E)$ and the kernel of $t_{\rm bg}$, so that the full $T$ matrix is continued.

\begin{figure*}[t]
    \centering
    \includegraphics[width=0.8\textwidth]{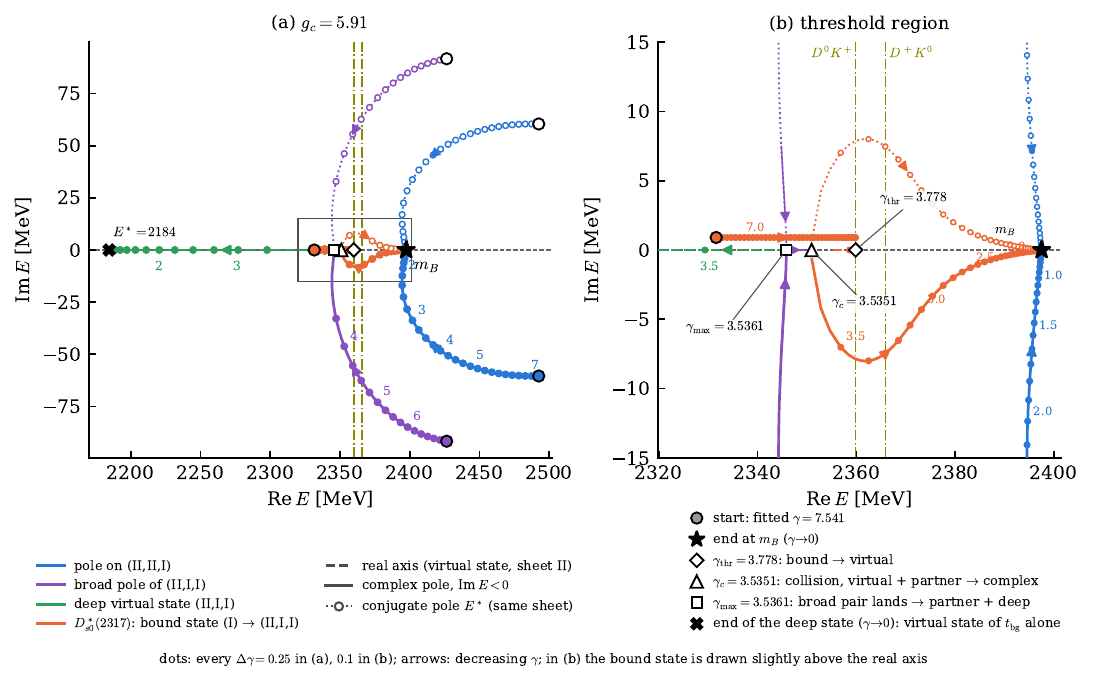}
    \caption{Trajectories of the poles of the charm $0^+$ sector when the $^3P_0$ strength $\gamma$ is reduced from its fitted value, $7.54$, to zero at fixed $g_c=5.91$, $\Lambda=1$~GeV and $\Lambda'=0.354$~GeV; (b) enlarges the threshold region.
Blue: second pole, on the sheet (II,II,I).
Orange: $D_{s0}^*(2317)$, bound state on the physical sheet down to $\gamma_{\rm thr}=3.78$ ($\Diamond$), then virtual state (dashed) and complex pole on the sheet (II,I,I).
Purple: broad pole of the sheet (II,I,I), which lands on the real axis at $\gamma_{\max}=3.536$ ($\square$) and splits into a virtual state that meets the $D_{s0}^*(2317)$ continuation at $\gamma_c=3.535$ ($\triangle$) and the deep virtual state (green), which ends for $\gamma\to0$ at the virtual state of the background amplitude, $E^*=2184$~MeV ($\times$).
Filled circles with black edge: fitted $\gamma$; star: bare mass $m_{\mathcal B}$, the end point of the blue and orange poles.
Open circles and dotted lines: complex-conjugate poles, on the same sheet.
Dots every $\Delta\gamma=0.25$ in (a) and $0.1$ in (b), with the value of $\gamma$ written next to them; arrows point along decreasing $\gamma$; dash-dotted lines: $D^0K^+$ and $D^+K^0$ thresholds.
In (b) the bound state is drawn slightly above the real axis for visibility.}
    \label{fig:trajectory}
\end{figure*}

The nature of the two poles is revealed by their trajectories when the strength $\gamma$ of the $^3P_0$ vertex is reduced at fixed $g_c$, $\Lambda$ and $\Lambda'$. This is illustrated in Fig.~\ref{fig:trajectory}.
At $\gamma=0$ the core decouples and the pole condition $E-m_{\mathcal B}-\Sigma(E)=0$ reduces to $E=m_{\mathcal B}$ on every Riemann sheet~\cite{Eden:1964zz}.
In the charm $0^+$ sector the second pole moves from $2493-61i$~MeV at the fitted $\gamma=7.54$ to $m_{\mathcal B}=2397.5$~MeV, with a width that vanishes as $\gamma^2$.
It lies on the sheet (II,II,I), which is reached from the physical region between the $D^+K^0$ and $D_s\eta$ thresholds: the second pole is the bare $c\bar s$ core shifted upwards by about $95$~MeV and broadened to $\Gamma\simeq120$~MeV by its $S$-wave coupling to $DK$.
 
The bound state moves in the opposite direction.
Its binding energy decreases from $28.2$~MeV and vanishes at $\gamma\simeq3.8$, about half the fitted value. Without the vector-exchange potential this happens earlier, at $\gamma\simeq5.0$, since the attractive $DK$ interaction lowers the coupling needed to bind the state.
Below this value the pole continues, as expected in an $S$ wave, as a virtual state on the sheet (II,I,I), which is unphysical for $D^0K^+$ only. It moves away from threshold and, about $9$~MeV below it, meets a second virtual state of the same sheet, after which the two form a pair of complex-conjugate poles.
This sequence of a bound state, a virtual state and a pair of complex poles is the generic behaviour of an $S$-wave pole with a negative effective range near threshold (here $r_0$ is positive at the fitted coupling, Table~\ref{tab:ERE}, but changes sign at $\gamma\simeq6$ and is about $-0.5$~fm at $\gamma\simeq3.8$, evaluated with isospin-averaged masses), as produced by a bare state coupled to the continuum~\cite{Baru:2010ww, Hanhart:2014ssa,Matuschek:2020gqe}, and the same pattern is found for the $D_{s1}(2460)$ as a function of the number of colours in Ref.~\cite{Liang:2026hnt}.
The sheet (II,I,I) contains a further pole of the model, shown in purple in Fig.~\ref{fig:trajectory}, at $2426.5-91.7i$~MeV for the fitted couplings.
It is a genuine solution of the pole condition: we obtain it also with the complex-scaling method when the $D^0K^+$ continuum is rotated by a larger angle than the $D^+K^0$ one, which exposes this sheet.
When $\gamma$ is reduced, this pole and its complex-conjugate partner on the same sheet move towards the real axis, meet at $\gamma_{\max}=3.536$, and continue as two virtual states: one meets the continuation of the $D_{s0}^*(2317)$ at $\gamma_c=3.535$, and the other moves away from threshold and ends, for $\gamma\to0$, at $2184$~MeV, where the amplitude of the vector-exchange potential alone has a virtual state.
As $\gamma\to0$ the poles of this sheet are thus connected to the bare mass and to this virtual state of the $DK$ interaction, and which of them ends where changes for $g_c\simeq6.0$, less than $2\%$ above its fitted value and well within its uncertainty (Table~\ref{tab:fitpars}).
Since the sheet (II,I,I) is reached from the physical region only in the $6$~MeV interval between the two $DK$ thresholds, and not at all in the isospin limit, this pole has no visible effect on the amplitude, and we do not interpret it as a state.
 
The $D_{s0}^*(2317)$ is therefore the state that the strong $S$-wave coupling of the core pulls below the $DK$ threshold, and it exists as a bound state only for $\gamma\gtrsim0.5\,\gamma_{\rm fit}$.
The dressed core sits at the momentum where its coupling to the continuum is concentrated, which explains the universality of $p_0$ in the charm and bottom sectors and its dependence on $\Lambda'$ (Table~\ref{tab:gc0}).
The bound state owes its existence to the coupling of the core and keeps a large core component, $P(c\bar s)\simeq43\%$ at $L=4.57$~fm, while most of its wave function lies in the $DK$ channels.
The existence of the second pole follows from the same strong $S$-wave coupling that binds the $D_{s0}^*(2317)$, but its position depends on the shape and range of the $^3P_0$ vertex, which the lattice data constrain only below and slightly above threshold, and should be regarded as model dependent.
 
A closer analogue is the unitarized meson model of van Beveren and Rupp~\cite{vanBeveren:2003kd}, in which a bare $c\bar s$ scalar is coupled to $DK$ through the $^3P_0$ mechanism. The $D_{s0}^*(2317)$ is generated by the strong coupling to the nearby $DK$ threshold and continues as a virtual state below threshold when the coupling is reduced, while the pole of the bare $c\bar s$ ground state is pushed upwards from $2.55$ to about $2.79$~GeV, and acquires a width of about $200$~MeV. Related quark-model coupled-channel calculations are the $^3P_0$ calculation of the $D_s$ spectrum by Hao, Lu and Zou~\cite{Hao:2022vwt} and the unquenched quark model of Ni, Li and Zhong~\cite{Ni:2021pce}, where the $D_{s0}^*(2317)$ and $D_{s1}(2460)$ masses cannot be described by bare $1P$ states and require sizable coupled-channel shifts. In our calculation the second pole plays the role of the pushed-up bare core, with a smaller shift from $2397.5$ to $2493$~MeV, and a smaller width of $\Gamma\simeq120$~MeV.

\subsection{Phase shifts, inelasticity and low-energy parameters}
\label{sec:res-scattering}

\begin{figure*}[t]
    \centering
    \includegraphics[width=0.7\textwidth]{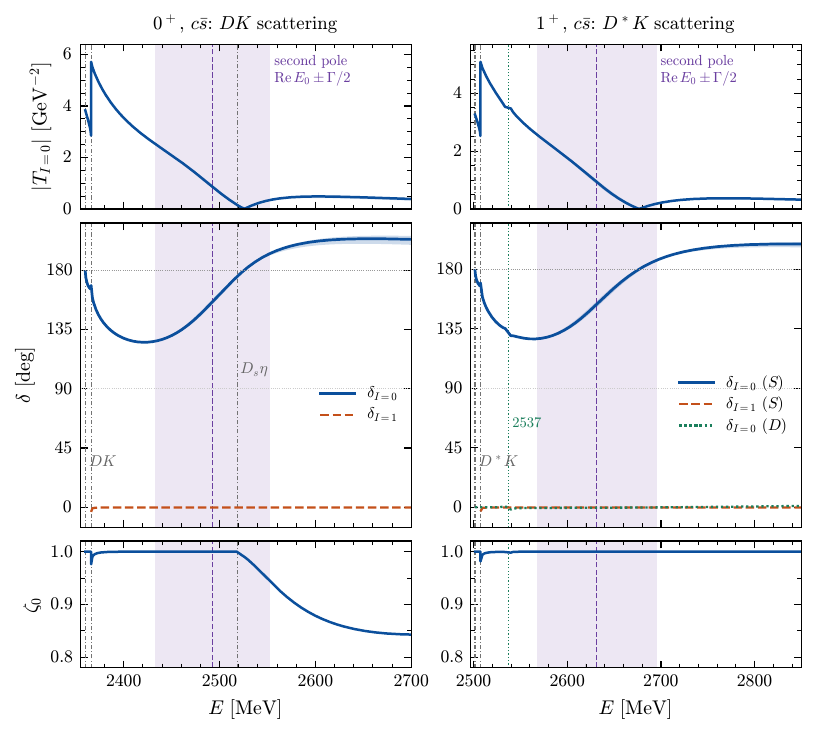}
    \caption{Modulus of the isoscalar $T$ matrix (top), phase shifts (middle) and inelasticity $\zeta_0=|S_{I=0}|$ (bottom) for $DK$ scattering with $J^P=0^+$ (left) and $D^*K$ scattering with $J^P=1^+$ (right). Lines: $\Lambda=1.0$~GeV; bands: variation for $\Lambda=0.8$--$1.2$~GeV. Solid: $I=0$ $S$ wave; dashed: $I=1$ $S$ wave; dotted: $I=0$ $D$ wave. The purple line and band mark ${\rm Re}\,E_0$ and ${\rm Re}\,E_0\pm\Gamma/2$ of the second pole, the grey vertical lines the thresholds of the model, and the vertical dotted line the narrow $D_{s1}(2536)$. Between the two $D^{(*)}K$ thresholds the phase is that of the $D^{(*)0}K^+$ channel and $|T_{I=0}|$ is not shown. A window of $\pm2$~MeV around the $D_{s1}(2536)$ is omitted.}
    \label{fig:phase-Ds}
\end{figure*}

\begin{figure*}[t]
    \centering
    \includegraphics[width=0.7\textwidth]{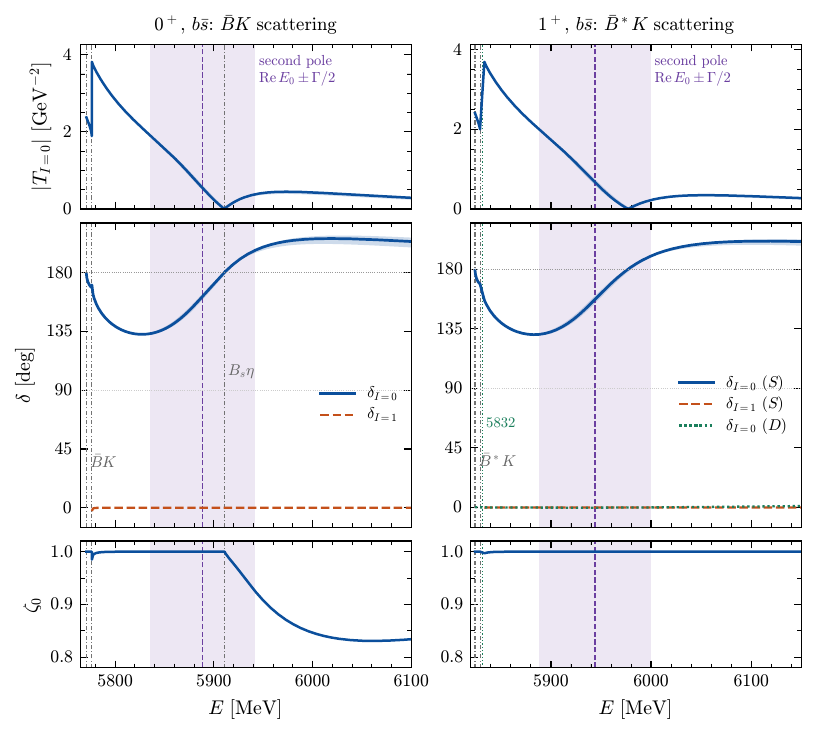}
    \caption{Same as Fig.~\ref{fig:phase-Ds} for $\bar BK$ ($J^P=0^+$) and $\bar B^*K$ ($J^P=1^+$) scattering. The vertical dotted line marks the $B_{s1}(5830)$.}
    \label{fig:phase-Bs}
\end{figure*}

Since the second poles lie far above the lowest thresholds, they cannot be read off directly from the finite-volume levels used in the fit. To see how they appear in scattering observables we show in Figs.~\ref{fig:phase-Ds} and~\ref{fig:phase-Bs} the modulus of the isoscalar $T$ matrix, the phase shifts and the inelasticity on the real axis, for the four sectors. Their main features are collected in Table~\ref{tab:phasefeatures}.

\begin{table*}[t]
    \centering
    \begin{tabular}{lcccc}
    \hline \hline
     & $c\bar s(0^+)$ & $c\bar s(1^+)$ & $b\bar s(0^+)$ & $b\bar s(1^+)$ \\ \hline
    ${\rm Re}\,E_0$ of the second pole [MeV] & 2493 & 2631 & 5888 & 5944 \\
    Minimum of $\delta_0$ [deg] ($E$ [MeV]) & 125 (2421) & 127 (2564) & 133 (5827) & 131 (5883) \\
    Maximum of $d\delta_0/dE$ [deg/MeV] ($E$ [MeV]) & 0.77 (2496) & 0.67 (2635) & 0.87 (5911) & 0.77 (5947) \\
    $\delta_0({\rm Re}\,E_0)$ [deg] & 156 & 154 & 162 & 159 \\
    $E$ at which $\delta_0=180^\circ$ [MeV] & 2526 & 2677 & 5910 & 5977 \\
    $\delta_0$ [deg] at the upper end $E_{\rm max}$ & 203 & 199 & 204 & 201 \\
    $\zeta_0(E_{\rm max})$ & 0.84 & 1.00 & 0.83 & 1.00 \\
    $E_{\rm max}$ [MeV] & 2700 & 2850 & 6100 & 6150 \\
    \hline \hline
    \end{tabular}
    \caption{Features of the isoscalar $S$-wave phase shifts and inelasticities for $\Lambda=1.0$~GeV.}
    \label{tab:phasefeatures}
\end{table*}

All four sectors show the same pattern. The phase starts at $180^\circ$ at threshold and first decreases, reaching $125^\circ$--$133^\circ$ some $50$--$70$~MeV above threshold. This is the usual behaviour of the amplitude above a bound state. It then turns upwards and rises through $180^\circ$ to about $200^\circ$. The fastest rise, $0.7$--$0.9$~deg/MeV, occurs at or slightly above ${\rm Re}\,E_0$ of the second pole (between $3$ and $23$~MeV above it), and is of the size expected for a width $\Gamma\simeq107$--$130$~MeV, $2/\Gamma\simeq0.9$--$1.1$~deg/MeV. The net increase from the minimum, $70^\circ$--$80^\circ$, is much smaller than the $180^\circ$ of an isolated narrow resonance, because the rise is superimposed on the decreasing phase of the bound state and of the direct interaction.

For the same reason the second pole does not show up as a peak of the amplitude. In the energy window of the pole $|T_{I=0}|$ decreases, and it (nearly) vanishes where $\delta_0$ crosses $180^\circ$, followed only by a low and flat maximum. A search for bumps in invariant-mass spectra dominated by the elastic amplitude would therefore not be sensitive to these states, instead the relevant observable is the energy dependence of the phase shift. Production reactions, with a different combination of pole and background, may show a different line shape.

In the $0^+$ sectors the scattering is elastic up to the $D_s\eta$ ($\bar{B}_s\eta$) threshold, above which $\zeta_0$ decreases smoothly to $0.83$--$0.84$ at the upper end of the energy range. In the $1^+$ sectors the model contains only the $D^*K$ ($\bar B^*K$) channels, so $\zeta_0=1$ by construction, up to the isospin-breaking dip mentioned below. This is a truncation of the model and not a prediction: the $D_s^*\eta$ ($B_s^*\eta$) threshold, at $2.660$ ($5.968$)~GeV in the model, lies inside the plotted range and above the second pole, and $\zeta_0$ would decrease above it, as it does above the $D_s\eta$ ($B_s\eta$) threshold for $0^+$. The $1^+$ inelasticity above that threshold should therefore not be regarded as predictions. The small dip of $\zeta_0$, to about $0.98$, at the upper $D^{(*)}K$ threshold and the tiny $I=1$ phase are isospin-breaking effects of the threshold splitting. The $D$-wave phase is below $1^\circ$ below the narrow $D_{s1}(2536)$ ($B_{s1}(5830)$) and rises by $180^\circ$ across it. The dependence on $\Lambda$ is weak, at most $8^\circ$ at the highest energies.

The scattering lengths and effective ranges are given in Table~\ref{tab:ERE}. The $DK$ and $D^*K$ values are not independent predictions, since the lattice levels of Ref.~\cite{Lang:2014yfa} enter the fit, but they provide a consistency check: they agree with the lattice analysis within $0.5\sigma$ and $1.6\sigma$ for $a_0$, respectively, and also with those extracted in Ref.~\cite{MartinezTorres:2014kpc} for $DK$. The bottom-sector values are predictions. $a_0$ for $\bar B^*K$ agrees with the lattice result of Ref.~\cite{Lang:2015hza} within one standard deviation, while $|a_0|$ for $\bar BK$ is larger by about $2.5$ standard deviations, consistent with the smaller binding energy found here ($50$~MeV against $64$~MeV on the lattice). The truncated expansion~\eqref{eq:ERE} is accurate up to $p\simeq100$~MeV and deviates visibly at larger momenta, so it cannot be used to locate the second poles.

\begin{table*}[t]
    \centering
    \begin{tabular}{lcccc}
    \hline \hline
     & \multicolumn{2}{c}{This work} & \multicolumn{2}{c}{Lattice} \\
     & $a_0$ [fm] & $r_0$ [fm] & $a_0$ [fm] & $r_0$ [fm] \\ \hline
    $DK$       & $-1.43$ & $0.20$ & $-1.33(20)$~\cite{Lang:2014yfa} & $0.27(17)$ \\
    $D^*K$     & $-1.29$ & $0.20$ & $-1.11(11)$~\cite{Lang:2014yfa} & $0.10(10)$ \\
    $\bar BK$  & $-1.10$ & $0.15$ & $-0.85(10)$~\cite{Lang:2015hza} & $0.03(15)$ \\
    $\bar B^*K$ & $-1.11$ & $0.12$ & $-0.97(16)$~\cite{Lang:2015hza} & $0.28(15)$ \\
    \hline \hline
    \end{tabular}
    \caption{Isoscalar $S$-wave scattering lengths and effective ranges for $\Lambda=1.0$~GeV obtained in the isospin limit with averaged meson masses. Over $\Lambda=0.8$--$1.2$~GeV they vary by at most $0.03$~fm ($a_0$) and $0.02$~fm ($r_0$). The $r_0$ of $\bar B^*K$ is sensitive to the fit range because the $B_{s1}(5830)$ lies only a few MeV above the averaged threshold.}
    \label{tab:ERE}
\end{table*}

\subsection{Residues and effective couplings}
\label{sec:res-couplings}

The coupling of each bound state to channel $\alpha$ is obtained from the residue of the $T$ matrix at the pole, $G_\alpha^2=\lim_{E\to E_0}(E-E_0)\,T_{\alpha\alpha}(p_0,p_0;E)$, evaluated at the binding momentum $p_0=i\kappa_\alpha$ of channel $\alpha$, Eq.~\eqref{eq:g-tbg}, and the coupling of the effective Lagrangian~\eqref{eq:mol_Lagrangian} follows from Eq.~\eqref{eq:gDK}.
The residues contain information complementary to the pole position.
They measure how strongly the pole affects the amplitude of each channel on the real axis, $T_{\alpha\beta}\simeq G_\alpha G_\beta/(E-E_0)$, and thus control the decay and production rates through that channel. Together with the pole positions they are the quantities that can be compared between models and with lattice amplitudes independently of the regularization.
For a bound state the momentum dependence of the same couplings determines the compositeness, Eq.~\eqref{eq:Xinf}, which reduces to Weinberg's model-independent relation~\cite{Weinberg:1965zz,Hyodo:2013nka} only for small binding.
The residues do not by themselves reveal the origin of a pole, which is better probed by its trajectory when the couplings of the Hamiltonian are varied.

\begin{table*}[t]
    \centering
    \begin{tabular}{lcccccccccc}
    \hline \hline
    $\alpha$ & $\kappa_\alpha$ & $g_{\alpha\mathcal B}(0)$ & $g_{\alpha\mathcal B}(p_0)$ & $G_\alpha(0)^2$ & $G_\alpha(p_0)^2$ & & \multicolumn{3}{c}{$\mathbf g_\alpha$ [GeV]} \\
     & [GeV] & \multicolumn{2}{c}{[GeV$^{-1/2}$]} & \multicolumn{2}{c}{[GeV$^{-1}$]} & & $\Lambda=0.8$ & $1.0$ & $1.2$ \\ \hline
    $D^0K^+$    & 0.147 & $-0.4824$ & $-0.5423$ & 0.1910 & 0.2346 & & 8.78 & 8.70 & 8.65 \\
    $D^+K^0$    & 0.162 & $-0.4827$ & $-0.5565$ & 0.1910 & 0.2453 & & 8.98 & 8.89 & 8.84 \\
    $D_s^+\eta$ & 0.377 & $\phantom{-}0.1898$ & $\phantom{-}0.3911$ & 0.0503 & 0.1647 & & 7.21 & 6.83 & 6.61 \\ \hline
    $B^-K^+$       & 0.207 & $-0.4807$ & $-0.6081$ & 0.2155 & 0.3293 & & 26.79 & 26.52 & 26.35 \\
    $\bar B^0K^0$  & 0.218 & $-0.4811$ & $-0.6251$ & 0.2155 & 0.3459 & & 27.44 & 27.15 & 26.98 \\
    $\bar B_s^0\eta$    & 0.401 & $\phantom{-}0.1774$ & $\phantom{-}0.4176$ & 0.0479 & 0.2065 & & 20.37 & 19.29 & 18.70 \\
    \hline \hline
    \end{tabular}
    \caption{Binding momenta $\kappa_\alpha$, bare vertices $g_{\alpha\mathcal B}$ ($S$ wave) and residues $G_\alpha^2$ at zero momentum and at $p_0=i\kappa_\alpha$ for $\Lambda=1.0$~GeV, and on-shell couplings $\mathbf g_\alpha$ of Eq.~\eqref{eq:gDK} for the three cutoffs $\Lambda$ (GeV), for the $D_{s0}^*(2317)$ (upper block) and the $B_{s0}^*$ (lower block). Over the cutoff range the bare vertices change by less than $1.5\%$, the residues at zero momentum by $\pm1.3\%$ ($DK$) and $\pm5\%$ ($D_s\eta$), and those at $p_0$ by $\pm1.4\%$ and $\pm9\%$ ($\pm11\%$ for $\bar{B}_s\eta$).}
    \label{tab:couplings}
\end{table*}

\begin{table*}[t]
    \centering
    \begin{tabular}{lcccc}
    \hline \hline
     & $\mathbf g_{DK}$ & $\mathbf g_{D_s\eta}$ & $\mathbf g_{\bar BK}$ & $\mathbf g_{\bar{B}_s\eta}$ \\ \hline
    This work ($\Lambda=1.0$~GeV) & 8.7, 8.9 & 6.8 & 26.5, 27.2 & 19.3 \\
    Ref.~\cite{Cleven:2014oka} & $9.0\pm0.5$ & $8.0\pm0.2$ & $30\pm1$ & $12\pm6$ \\
    Ref.~\cite{Faessler:2007gv} (local; non-local, $\Lambda=1$~GeV) & 8.98; 11.26 & --- & --- & --- \\
    Ref.~\cite{Guo:2006fu} & 10.2 & 5.9 & --- & --- \\
    Ref.~\cite{Guo:2015dha} & $9.30^{+0.04}_{-0.12}$ & --- & --- & --- \\
    \hline \hline
    \end{tabular}
    \caption{On-shell couplings (GeV) of the $D_{s0}^*(2317)$ and $B_{s0}^*$ to their channels; for this work the two entries are the $D^0K^+$ and $D^+K^0$ ($B^-K^+$ and $\bar B^0K^0$) couplings. Here and in Refs.~\cite{Cleven:2014oka,Faessler:2007gv} $\mathbf g_{DK}$ is the coupling to each charged channel, Eq.~\eqref{eq:mol_Lagrangian}; Ref.~\cite{Faessler:2007gv} uses the compositeness condition ($Z=0$).}
    \label{tab:couplings_lit}
\end{table*}

Table~\ref{tab:couplings} gives, for the $D_{s0}^*(2317)$ and the $B_{s0}^*$, the bare vertices and the residues at zero momentum and at the binding momentum $p_0=i\kappa_\alpha$, and the couplings $\mathbf g_\alpha$ for the three cutoffs.
At zero momentum the two $DK$ residues agree to $0.02\%$, as the bare vertices do, reflecting the isospin symmetry of the $^3P_0$ vertex.
On shell they differ: the $D^+K^0$ residue is $4.6\%$ larger, and its coupling $2.2\%$ larger, because its binding momentum is larger, $\kappa=0.162$ against $0.147$~GeV, and the vertex grows at imaginary momentum.
At zero momentum the bare $D_s\eta$ vertex is smaller than the $DK$ one by a factor $2.5$, from the $s\bar s$ content of the $\eta$ and the factor $\bar m_n/m_s$ of Eq.~\eqref{eq:gammaeff}. The dressed ratio $G_{D_s\eta}(0)^2/G_{DK}(0)^2=0.26$ is $1.7$ times the bare one, $0.15$.
At the binding momenta the ratio of the residues is $0.70$, $1.35$ times the ratio of the bare vertices at the same momenta, $0.52$ ($1.29$--$1.47$ over the cutoff range).
Most of the increase of the on-shell $D_s\eta$ coupling therefore comes from the large binding momentum of this channel, $\kappa=0.377$~GeV, where the vertex is twice its value at zero momentum (against $1.12$ times for $D^0K^+$), and the $DK\to D_s\eta$ transition potential, from $K^*$ and $D^*$ exchange, adds $30$--$50\%$ to the residue.

The couplings are $\mathbf g_{D^0K^+}=8.70$~GeV and $\mathbf g_{D^+K^0}=8.89$~GeV ($\sqrt2\,\mathbf g_{DK}\simeq12.4$~GeV for the isoscalar combination) and $\mathbf g_{D_s\eta}=6.83$~GeV, changing by about $1\%$ and $+6/-3\%$ over the cutoff range.
They are on-shell couplings, defined, as in the approaches compared in Table~\ref{tab:couplings_lit}, by the residue of the amplitude at the pole.
Our $\mathbf g_{DK}$ agrees with the $9.0\pm0.5$~GeV of Ref.~\cite{Cleven:2014oka}, obtained with the same effective Lagrangian, and with the local result of Ref.~\cite{Faessler:2007gv} and Ref.~\cite{Guo:2015dha}, and is $13$--$15\%$ below the $10.2$~GeV of Ref.~\cite{Guo:2006fu}.
This does not contradict the sizable bare-core component, $Z\simeq0.51$: for a binding momentum comparable with the range of the vertex the on-shell coupling is not fixed by $1-Z$, as it would be for a shallow state, and the momentum dependence of the vertex increases it by about $10\%$ with respect to zero momentum.
For the $D_s\eta$ coupling we find $(\mathbf g_{D_s\eta}/\mathbf g_{DK})^2\simeq0.60$ ($0.57$--$0.66$ over the cutoff range), between the $0.34$ of Ref.~\cite{Guo:2006fu} and the $0.79$ of Ref.~\cite{Cleven:2014oka}.
Since the $D_s\eta$ residue is $3.3$ times larger than at zero momentum, this is the coupling most sensitive to the form of the vertex at large binding momentum, and it can be tested by a lattice calculation of the coupled $DK$--$D_s\eta$ system.

In the bottom sector the two $\bar BK$ residues agree to $0.04\%$ at zero momentum and differ by $5\%$ on shell, and $G_{\bar{B}_s\eta}^2/G_{\bar BK}^2=0.22$ at zero momentum and $0.63$ at the binding momenta, $1.6$ and $1.33$ times the corresponding bare ratios.
The couplings are $\mathbf g_{B^-K^+}=26.5$~GeV, $\mathbf g_{\bar B^0K^0}=27.2$~GeV and $\mathbf g_{\bar{B}_s\eta}=19.3$~GeV, with $(\mathbf g_{\bar{B}_s\eta}/\mathbf g_{\bar BK})^2=0.49$--$0.56$.
The ratio $\mathbf g_{\bar BK}/\mathbf g_{DK}=3.05$ is close to $m_B/m_D=2.83$, as expected from the heavy-quark scaling $\mathbf g\propto m_H$.
A factor $2.6$ comes from the normalization of Eq.~\eqref{eq:gDK} and a factor $1.18$ from the residues, which on shell are $40\%$ larger in the bottom sector (against $13\%$ at zero momentum) because the $B_{s0}^*$ is more deeply bound, $\kappa=0.207$ against $0.147$~GeV. The ratio is thus a consistency check of the extrapolation rather than an independent test.
Ref.~\cite{Cleven:2014oka} finds $\mathbf g_{\bar BK}=30\pm1$~GeV, $10$--$13\%$ above ours, a ratio $\mathbf g_{\bar BK}/\mathbf g_{DK}=3.3$, and $\mathbf g_{\bar{B}_s\eta}=12\pm6$~GeV, compatible with ours within $1.2\sigma$.

\section{Summary}
\label{sec:summary}

We have performed a detailed study of the $D_{s0}^*(2317)$, together with its $1^+$ partners and its bottom-strange analogues, in the NPHF that combines an updated Godfrey--Isgur quark model, the $^3P_0$ pair-creation mechanism and light-vector-meson exchange.
With respect to previous analyses in this framework, the $0^+$ sector includes the isospin-resolved $D^0K^+$ and $D^+K^0$ channels and the $D_s^+\eta$ channel, the $1^+$ sector contains the $S$- and $D$-wave $D^*K$ channels normalized consistently with the $0^+$ sector, and the poles are searched for in the infinite volume with the complex-scaling method.
The three free parameters are fixed by the finite-volume levels of Refs.~\cite{Lang:2014yfa,Bali:2017pdv}, which are well described ($\chi^2/\mathrm{dof}\simeq0.73$) for cutoffs $\Lambda=0.8$--$1.2$~GeV, and the bottom sector is obtained from heavy-quark flavor symmetry without new parameters.
In the normalization of Ref.~\cite{Yang:2021tvc} the fitted parameters are consistent with those found there within the uncertainties.

The $D_{s0}^*(2317)$ is found at $2331.6$~MeV, $28.2$~MeV below the $D^0K^+$ threshold, with a bare-core probability of $43\%$ and a $D_s\eta$ probability of $1.0\%$ at $L=4.57$~fm.
Refits with reduced channel spaces show that the $D_s\eta$ channel lowers the mass by $1.7$~MeV ($2.4$~MeV for the $B_{s0}^*$), and that the isospin-resolved $DK$ channels lower it by a further $3.5$~MeV ($3.3$~MeV), mostly because the state is bound with respect to the lowest charged threshold. The full $13.8$~MeV offset from the measured mass is attributed to the lattice input.
Although the $D_s\eta$ probability is small, because the channel is $187$~MeV off shell, its coupling is not: the on-shell couplings are $\mathbf g_{DK}\simeq8.7$--$8.9$~GeV and $\mathbf g_{D_s\eta}\simeq6.8$~GeV, the latter enhanced mainly by the large binding momentum at which the $D_s\eta$ vertex is probed and by $30$--$50\%$ in the residue through the $DK\to D_s\eta$ transition potential.
The $DK$ coupling agrees with chiral unitary and molecular approaches, and $(\mathbf g_{D_s\eta}/\mathbf g_{DK})^2\simeq0.6$ lies between their values.
The $D_{s1}(2460)$, $D_{s1}(2536)$ and $D_{s2}^*(2573)$ are reproduced within $3.4$~MeV, the latter two as almost pure $c\bar s$ states.

Without any refit, the $B_{s0}^*$ is predicted at $5721.2$~MeV, with $P(b\bar s)\simeq59\%$, $22.3$~MeV above the narrow state recently observed by LHCb in $B_s^0\pi^0$~\cite{LHCb:2026knl}, and its $1^+$ partner $51.6$~MeV higher.
The model reproduces about two thirds of the experimental binding in both the charm and bottom sectors, which is consistent with a common origin of the missing binding in the charm lattice input and with the identification of the LHCb state as the bottom partner of the $D_{s0}^*(2317)$.

In each sector, the complex-scaling method reveals a second, broad pole above the lowest threshold, at $2493-61i$ and $2632-64i$~MeV for the $c\bar s$ $0^+$ and $1^+$ sectors and at $5888-54i$ and $5944-56i$~MeV for $b\bar s$.
All four lie at nearly the same complex momentum, $p_0\simeq(0.34$--$0.35)-i(0.08$--$0.09)$~GeV, which matches the mean momentum of the $^3P_0$ coupling distribution of the bare core, the same in the charm and bottom sectors and set by the cutoff $\Lambda'$, and which explains the nearly equal separations from the bound states ($161$--$167$~MeV for $0^+$ and $169$--$171$~MeV for $1^+$). Switching off the vector-exchange potential leaves this momentum almost unchanged and roughly doubles the width.
When the $^3P_0$ coupling is switched off, the second pole of the charm $0^+$ sector ends at the bare mass, which identifies it as the bare $c\bar s$ core pushed up by about $95$~MeV and broadened by the $DK$ continuum, while the $D_{s0}^*(2317)$ leaves the physical sheet at about half the fitted coupling.
The position of the dressed core depends on the range of the $^3P_0$ vertex and is model dependent. On the real axis it does not produce a peak of the amplitude: the isoscalar $DK$ phase shift, which first falls from $180^\circ$ to about $125^\circ$, rises again through $180^\circ$ to about $200^\circ$, most rapidly near $2.5$~GeV. The same pattern is found in the other three sectors. This behaviour, together with the scattering lengths $a_0=-1.43$, $-1.29$, $-1.10$ and $-1.11$~fm obtained for $DK$, $D^*K$, $\bar BK$ and $\bar B^*K$, can be tested by lattice calculations of the scattering amplitudes above threshold.

The picture that emerges is that of a near-threshold state shaped by three ingredients of different origin: the gap between the bare core and the threshold, the momentum scale of the $^3P_0$ coupling, and the strength of the direct channel-channel interaction. The same mechanism generates a second pole that is not a new hadron but the continuation of the same core on another sheet---a prediction that lattice calculations above threshold can test. The bottom sector provides a direct test of heavy-quark flavor symmetry, while the residual offsets from the measured masses point to the lattice input as the main limitation of the present analysis. Fitting the levels above threshold and applying the framework to other near-threshold states would make this framework a quantitative link between the quark model and lattice QCD.

\begin{acknowledgments}
This work is partly supported by the National Natural Science Foundation of China (NSFC) under Grants Nos.~12275046, 12547111, 12175239 and 12221005, and by the Chinese Academy of Sciences under Grant No. YSBR-101.
\end{acknowledgments}

\appendix

\section{Parameters of the updated quark model}
\label{app:GI}

The relativized model of Ref.~\cite{Godfrey:1985xj} is refitted to the masses of well-established mesons far from open thresholds~\cite{ParticleDataGroup:2026mpi}, with the parametrization of Refs.~\cite{Yang:2021tvc,Yang:2022vdb} and two additions: the isospin-breaking mass difference $\delta m=m_d-m_u$, and a separate smearing parameter $\epsilon_c^{l}$ of the contact hyperfine term for the light pseudoscalars $\pi$, $\eta$ and $\eta'$, while $\epsilon_c$ applies to all other mesons.
The light pseudoscalar masses are known with uncertainties much smaller than those of the heavier mesons; with a common $\epsilon_c$ they would dominate the $\chi^2$ and drive the hyperfine interaction of the heavy-light states, and the separate parameter absorbs this effect without changing the description of the heavy-light and heavy mesons.
The fitted values are compared in Table~\ref{tab:GIpars} with those of Ref.~\cite{Yang:2022vdb} and of the original GI model.
The largest changes with respect to Ref.~\cite{Yang:2022vdb} are a heavier light quark, $\tfrac12(m_u+m_d)=273$ against $264$~MeV, a smaller $\sigma_0$, and a stronger tensor term, while the confinement parameters and the heavy-quark masses are nearly unchanged.

\begin{table*}[t]
    \centering
    \begin{tabular}{llccc}
    \hline \hline
     & Parameter & This work & Ref.~\cite{Yang:2022vdb} & GI~\cite{Godfrey:1985xj} \\ \hline
    Masses & $\tfrac12(m_u+m_d)$ & 273 MeV & 264 MeV & 220 MeV \\
           & $m_d-m_u$          & 5.77 MeV & --- & --- \\
           & $m_s$              & 502 MeV & 497 MeV & 419 MeV \\
           & $m_c$              & 1720 MeV & 1720 MeV & 1628 MeV \\
           & $m_b$              & 5064 MeV & 5065 MeV & 4977 MeV \\ \hline
    Potentials & $b$            & 0.18 GeV$^2$ & 0.18 GeV$^2$ & 0.18 GeV$^2$ \\
               & $c$            & $-425$ MeV & $-426$ MeV & $-253$ MeV \\ \hline
    Relativistic effects & $\sigma_0$ & 1.35 GeV & 1.45 GeV & 1.80 GeV \\
           & $s$                  & 1.62 & 1.55 & 1.55 \\
           & $\epsilon_c$         & $-0.204$ & $-0.194$ & $-0.168$ \\
           & $\epsilon_c^{l}$ ($\pi$, $\eta$, $\eta'$) & $-0.219$ & --- & --- \\
           & $\epsilon_t$         & $-0.343$ & $-0.016$ & $0.025$ \\
           & $\epsilon_{\rm so(V)}$ & $-0.261$ & $-0.277$ & $-0.035$ \\
           & $\epsilon_{\rm so(S)}$ & $-0.256$ & $-0.289$ & $0.055$ \\
    \hline \hline
    \end{tabular}
    \caption{Parameters of the relativized quark model in this work, in Ref.~\cite{Yang:2022vdb} and in the original GI model~\cite{Godfrey:1985xj}. In this work $m_u=270.5$~MeV and $m_d=m_u+\delta m=276.3$~MeV.}
    \label{tab:GIpars}
\end{table*}

\section{Kinematics of the second poles}
\label{app:kinematics}
 
\paragraph{Exposure in complex scaling.}
Near the threshold $W_\alpha$ of channel $\alpha$, $E-W_\alpha\simeq q^2/2\mu$, so the rotation $q\to q\,e^{-i\theta}$ maps the continuum onto the ray $\arg(E-W_\alpha)=-2\theta$.
A pole $E_0$ becomes an isolated eigenvalue once the ray has passed it, which gives Eq.~\eqref{eq:thetamin},
\begin{equation}
    \theta>\theta_{\min}=\tfrac12\left|\arctan\frac{{\rm Im}\,E_0}{{\rm Re}\,E_0-W_\alpha}\right| .
\end{equation}
For the charm $0^+$ pole at $\Lambda=1$~GeV, $E_0-W_{D^0K^+}=132.8-60.6i$~MeV gives $\theta_{\min}=12.3^\circ$, and $12.8^\circ$ for $D^+K^0$; over the three cutoffs and four sectors the largest value is $14.1^\circ$ ($c\bar s(1^+)$, $D^{*+}K^0$).
The closed $D_s\eta$ ($\bar{B}_s\eta$) channel does not constrain $\theta$: the pole lies below its threshold, on its physical sheet.
 
\paragraph{Mass and width from $p_0$.}
Writing $p_0=p_r+ip_i$ and expanding $E_\alpha(p)=\omega_a(p)+\omega_b(p)$, $\omega_i(p)=\sqrt{m_i^2+p^2}$, around $p_r$,
\begin{equation}
\begin{split}
    E_0&\simeq E_\alpha(p_r)+i\,p_i\,v-\tfrac12\,p_i^2\,E_\alpha''(p_r),\\
    v&=p_r\left(\frac{1}{\omega_a}+\frac{1}{\omega_b}\right),\qquad
    E_\alpha''=\frac{m_a^2}{\omega_a^3}+\frac{m_b^2}{\omega_b^3},
\end{split}
    \label{eq:expandp0}
\end{equation}
with $\omega_i$ evaluated at $p_r$. Hence
\begin{equation}
    M\simeq E_\alpha(p_r)-\tfrac12\,p_i^2\,E_\alpha''(p_r),\qquad \frac{\Gamma}{2}\simeq v\,|p_i| ,
    \label{eq:MGammap0}
\end{equation}
which reproduce the poles within $0.3$~MeV (Table~\ref{tab:p0kin}).
For the charm $0^+$ pole, $\omega_a=1.8974$, $\omega_b=0.6006$~GeV, $E_\alpha(p_r)=2.4980$~GeV, $E''_\alpha=1.635$~GeV$^{-1}$ and $v=0.750$ give $M=2.4927$~GeV and $\Gamma/2=60.3$~MeV.
The non-relativistic forms $E_0-W\simeq p_0^2/2\mu$ and $\Gamma/2\simeq p_r|p_i|/\mu$ are accurate only to $10$--$15\%$ at these momenta.
 
\begin{table*}[t]
    \centering
    \begin{tabular}{lccccc}
    \hline \hline
     & channel & $\mu$ [GeV] & $v$ & $M$ [MeV] & $\Gamma/2$ [MeV] \\ \hline
    $c\bar s(0^+)$ & $D^0K^+$     & 0.390 & 0.750 & 2492.7 / 2492.7 & 60.3 / 60.6 \\
    $b\bar s(0^+)$ & $B^-K^+$     & 0.451 & 0.642 & 5888.3 / 5888.3 & 53.2 / 53.5 \\
    $c\bar s(1^+)$ & $D^{*0}K^+$  & 0.396 & 0.738 & 2631.4 / 2631.5 & 63.7 / 64.0 \\
    $b\bar s(1^+)$ & $B^{*-}K^+$  & 0.452 & 0.647 & 5943.8 / 5943.8 & 55.5 / 55.8 \\
    \hline \hline
    \end{tabular}
    \caption{Reduced mass $\mu$ and relative velocity $v$ of the lowest channel at ${\rm Re}\,p_0$, and masses and half-widths of the second poles: the first value is reconstructed from $p_0$ with Eq.~\eqref{eq:MGammap0}, the second is the complex-scaling result ($\Lambda=1.0$~GeV).}
    \label{tab:p0kin}
\end{table*}
 
\paragraph{The $^3P_0$ coupling distribution.}
For an $S$-wave channel the vertex of Eq.~\eqref{eq:g3P0}, with the harmonic-oscillator expansions of the wave functions, reads
\begin{equation}
\begin{split}
    g_{\alpha\mathcal B}(q)&=\gamma_{\rm eff}\,f_\alpha\sum_{ijk}\frac{N^A_iN^B_jN^C_k}{\lambda_{ijk}^{3/2}}\\
    &\quad\times\left[\eta_{ijk}(\eta_{ijk}-1)\,q^2+\frac{3}{\lambda_{ijk}}\right]e^{-\xi_{ijk}q^2/2}\,e^{-q^2/2\Lambda'^2},
\end{split}
\end{equation}
where $N_i$ and $\beta_i$ are the expansion coefficients and ranges of the core ($A$) and meson ($B$, $C$) wave functions, $\lambda_{ijk}=\sum_X(i_X\beta_X^2)^{-1}$, and $\eta_{ijk}$, $\xi_{ijk}$ depend on the quark-mass fractions.
The distribution $q^2|g_{\alpha\mathcal B}(q)|^2$ is therefore a polynomial in $q^2$ times Gaussians whose width is set jointly by the overlaps and by $\Lambda'$; without the cutoff its maximum would lie at $q\simeq0.50$--$0.56$~GeV, and the first node of $g_{\alpha B}$ lies at $q\simeq1.1$--$1.2$~GeV, far from the poles.

\bibliographystyle{apsrev4-2}
\bibliography{Ds2317_refs_v3}

\end{document}